\makeatother
\documentclass[aps,prb,reprint,superscriptaddress,amsmath,amssymb,longbibliography,floatfix]{revtex4-2}
\usepackage{physics}
\usepackage{amsmath, amssymb, amsthm}
\usepackage{iftex}
\ifpdf\else
    \ifXeTeX\else
        \PassOptionsToPackage{dvipdfmx}{graphicx}
        \PassOptionsToPackage{dvipdfmx}{hyperref}
    \fi
\fi
\usepackage{graphicx}
\usepackage{enumerate}
\usepackage{ascmac}
\usepackage{fancybox}
\usepackage{fancyhdr}
\usepackage{bm}
\usepackage{siunitx}
\usepackage{url}
\usepackage{framed}
\usepackage[colorlinks=true,linkcolor=blue,citecolor=blue,urlcolor=blue]{hyperref}

\begin{document}
\pagestyle{myheadings}

\title{Non-Hermitian topology of quantum many-body feedback control}
\author{Junxuan Wen}
\affiliation{Department of Applied Physics, Graduate School of Engineering,
The University of Tokyo, Tokyo 113-8656, Japan}
\author{Zongping Gong}
\affiliation{Department of Applied Physics, Graduate School of Engineering,
The University of Tokyo, Tokyo 113-8656, Japan}
\author{Takahiro Sagawa}
\affiliation{Department of Applied Physics, Graduate School of Engineering,
The University of Tokyo, Tokyo 113-8656, Japan}
\affiliation{Quantum-Phase Electronics Center (QPEC), The University of Tokyo,
7-3-1 Hongo, Bunkyo-ku, Tokyo 113-8656, Japan}
\affiliation{Inamori Research Institute for Science (InaRIS), Kyoto-shi, Kyoto 600-8411, Japan}
\date{December 20, 2026}

\begin{abstract}
    The interplay between quantum measurement and feedback gives rise to nonequilibrium topological phases characterized by the non-Hermitian topology of quantum channels. Despite recent advances, a general framework for characterizing such topology in many-body systems under measurement and feedback remains elusive.
    Here, we develop a framework for the point-gap topology of discrete quantum feedback control in one-dimensional many-body systems with strong $U(1)$ symmetry. We define a many-body topological invariant by the spectral winding under flux insertion, which recovers the conventional definition in the single-particle case. Remarkably, the definition should rely on the full feedback control protocol rather than the quantum channel alone. 
    Through prototypical models, we demonstrate that measurement-conditioned feedback gives rise to collective dynamics with nontrivial topology even in the absence of explicit interparticle interactions in the feedback Hamiltonians.
    Our results provide a framework for understanding collective transport and relaxation in feedback-controlled quantum many-body systems from a topological perspective.
\end{abstract}

\maketitle

\section{Introduction}
Non-Hermitian topology has emerged as a powerful framework for understanding the physics of open, dissipative, and nonequilibrium systems \cite{PhysRevLett.120.146402,RevModPhys.93.015005,Yang_2024}. In particular, the complex eigenspectra of non-Hermitian operators allow for point-gap topology and give rise to topological phenomena without Hermitian counterparts \cite{Ashida02072020,Gong2018,Kawabata2019,PhysRevB.99.235112}. Such non-Hermitian topological phenomena have been experimentally observed in various platforms such as photonic systems, electrical circuits, and active mechanical metamaterials \cite{Sebastian2020,Helbig2020,Ananya2020}. While widely discussed as an extension of quantum mechanics, its scope has expanded to classical nonequilibrium systems, where topology has been used to characterize collective dynamics in active matter \cite{Sone_2026} and transport and relaxation dynamics in classical stochastic processes \cite{Murugan2017,Tang2021,Sawada_2024,Sawada_2024_2,Nakagawa2026}.

Quantum systems subjected to measurements and feedback operations conditioned on the measurement outcomes provide a platform for realizing and engineering phenomena analogous to those in non-Hermitian systems \cite{Wiseman_Milburn_2009}. Recently, a framework for characterizing the topology of completely positive and trace-preserving (CPTP) maps describing quantum feedback control has been formulated \cite{Nakagawa2025,Wen2026}. The robust unidirectional transport and the non-Hermitian skin effect (NHSE) have been reported as characteristic phenomena of topological feedback control \cite{Nakagawa2025}. Furthermore, the symmetry classification of quantum feedback control has been developed by taking into account the constraints imposed by complete positivity and quantum measurements \cite{Nakagawa2025,Wen2026}.

Quantum feedback control has attracted considerable attention from several perspectives. It finds a large variety of practical applications to the stabilization of quantum states and coherent dynamics \cite{Sayrin2011Nature,Vijay2012}, quantum noise suppression \cite{Wiseman_Milburn_2009}, and feedback cooling \cite{Bushev2006,Rossi2018,Magrini2021,Kumasaki2025,Kumasaki2026}. 
Furthermore, as exemplified by Maxwell's demon, feedback control is intrinsically connected to thermodynamics \cite{Parrondo2015}. 
Information obtained from the measurement can be used for work extraction and entropy reduction through feedback, as established theoretically by generalized second laws and fluctuation theorems \cite{Sagawa2008,Goold2016,Yada2022} and tested on various experimental platforms \cite{Toyabe2010,Masuyama2018,Yada2025}.

Recently, the study of feedback control in quantum many-body systems has come within reach, and is advancing rapidly both experimentally and theoretically. On the experimental side, feedback has been used in superconducting quantum processors to stabilize coherent many-body dynamics and to observe measurement- and feedback-driven phase transitions \cite{Dong2026,Wu2026}. Advances in site-resolved measurements and local control in ultracold atomic systems have also provided further tools for many-body feedback \cite{Bakr2009Nature,Sherson2010Nature,PhysRevLett.133.063401,Endres2016Science}. On the theoretical side, feedback has been shown to induce entanglement and absorbing-state transitions in quantum circuits \cite{Sierant2023,O'Dea2024} as well as skin effects \cite{Wang2024,Liu2024}, and information thermodynamics has been extended to many-body systems \cite{Nakai2026}. Despite this progress, a general framework for defining and analyzing the topology of many-body feedback control is still lacking, as existing formulations have been restricted to single-particle systems \cite{Nakagawa2025,Wen2026}. This gap motivates the search for topological invariants that characterize collective information-driven transport and relaxation in large systems under measurement and feedback.

In this work, we develop a framework for the point-gap topology of quantum many-body feedback control in one dimension with strong $U(1)$ symmetry. Our construction is based on flux insertion, which was originally introduced to express the quantized Hall conductance as a topological invariant without relying on band theory \cite{PhysRevB.31.3372} and has been extended to non-Hermitian systems with disorder \cite{Gong2018} and many-body interactions \cite{Kawabata_2022}. Specifically, we represent the CPTP map as a non-Hermitian matrix acting on the doubled Hilbert space \cite{JAMIOLKOWSKI1972275,CHOI1975285,Min2013,Wood2015}, insert a flux into only one of the two factors of this space, and define a many-body topological invariant as the winding number of the resulting complex spectral flow. This invariant remains well defined in the presence of many-body effects and recovers the conventional Bloch winding number for single-particle systems with weak translational symmetry \cite{Nakagawa2025}. Notably, the invariant is not determined by the CPTP map alone but depends on the underlying feedback protocol, i.e., on how the map is composed of measurements and conditional operations.

We apply this framework to many-body generalizations of the chiral Maxwell's demon \cite{Nakagawa2025,Wen2026}, a prototypical model of topological feedback control. In these many-body chiral Maxwell's demons, all site occupations are measured, and potential barriers are then placed according to the measured particle configuration. Although the feedback Hamiltonians contain no interparticle interactions, such configuration-dependent feedback generates collective dynamics with nontrivial topology. For two particles, we show numerically and analytically that collective pair propagation produces spectral loops that persist as the system size increases. While such stable loops arise from particles bound by strong interactions in non-Hermitian many-body Hamiltonians \cite{Kawabata_2022}, here they are generated by measurement-conditioned feedback. At and near half filling, the relevant degrees of freedom are mobile hole defects in a dense background of particles, whose directed motion and relaxation are captured by the point-gap topology of the corresponding sectors. In both models, we also find that eigenmodes accumulate near a boundary under open boundary conditions (OBCs), which is consistent with the NHSE. 
It is worth noting that our models require only site-resolved occupation measurements and local potential barriers conditioned on the measurement outcomes, both of which are established techniques for ultracold atoms in optical lattices and tweezer arrays~\cite{Bakr2009Nature,Sherson2010Nature,PhysRevLett.133.063401,Endres2016Science}. Many-body chiral Maxwell's demons are therefore promising candidates for the experimental realization of many-body topological feedback control on such platforms.

Our results extend the topological characterization of quantum feedback control to many-body systems, and show that measurement-conditioned feedback can generate collective dynamics captured by nontrivial point-gap topology without explicit interparticle interactions. Our framework provides a basis for understanding and designing collective transport and relaxation in feedback-controlled quantum many-body systems from a topological perspective.

This paper is organized as follows. In Sec.~\ref{sec:framework}, we define the many-body topological invariant of quantum feedback control after reviewing the basic setup and formulation of discrete quantum feedback control.
In Sec.~\ref{sec:two-particle}, we study a two-particle chiral Maxwell's demon and analyze the formation of pair loops and the boundary accumulation of eigenmodes. In Sec.~\ref{sec:half-filling}, we investigate feedback control at and near half filling and characterize the dynamics of hole defects in terms of the point-gap topology.

\section{Setup and General Framework}
\label{sec:framework}
In this section, we present the general framework for the topology of quantum many-body feedback control. In Secs.~\ref{sec:feedback} and \ref{sec:symmetry}, we review the description of discrete quantum feedback control by CPTP maps \cite{Nakagawa2025,Wen2026} and the strong and weak $U(1)$ symmetries of CPTP maps \cite{Buca_2012,deGroot2022}, respectively. Our main general results are presented in Secs.~\ref{sec:invariant} and \ref{sec:single-bloch}. In Sec.~\ref{sec:invariant}, we introduce a flux insertion that acts on only one factor of the doubled Hilbert space, and define a many-body topological invariant as the winding number of the resulting spectral flow. In Sec.~\ref{sec:single-bloch}, we show that this invariant recovers the Bloch winding number of Ref.~\cite{Nakagawa2025} in the single-particle case.

\subsection{Quantum feedback control}
\label{sec:feedback}
We consider discrete quantum feedback control on a one-dimensional lattice. A feedback cycle can contain arbitrary quantum measurements and feedback operations conditioned on preceding outcomes. 
Let $\gamma_i=(m_1,\ldots,m_i)$ denote the measurement record up to step $i$, with $\gamma_0$ the empty record and $\gamma=\gamma_n$. To allow adaptive measurements, we write the measurement operators as $M^{(i)}_{m_i|\gamma_{i-1}}$ and require
\begin{equation*}
 \sum_{m_i}\bigl(M^{(i)}_{m_i|\gamma_{i-1}}\bigr)^\dagger
 M^{(i)}_{m_i|\gamma_{i-1}}=I
\end{equation*}
for every preceding record. For nonadaptive measurements, this dependence on $\gamma_{i-1}$ is absent.
To distinguish measurements from feedback operations, we assume that feedback operations are continuous-time evolutions under certain feedback Hamiltonians conditioned on the measurement outcomes \cite{Wen2026}. For a cycle with $n$ steps of measurement and feedback, the unconditional CPTP map $\mathcal{E}$ is
\begin{gather}
    \mathcal{E}(\rho) = \sum_{\gamma}^{} K_\gamma \rho K_\gamma^\dag, \label{CPTPmap} \\
    K_\gamma = \overleftarrow{\prod_{i=1}^{n}} U_{\gamma_i}^{(i)}(\tau_i) M_{m_i | \gamma_{i-1}}^{(i)}, \\
    U_{\gamma_i}^{(i)}(\tau_i) = e^{-i H_{\gamma_i}^{(i)} \tau_i}, 
\end{gather}
where $H_{\gamma_i}^{(i)}$ is the feedback Hamiltonian conditioned on the preceding measurement outcomes $\gamma_i$, and $\tau_i$ is the duration of the $i$th feedback operation. The arrow indicates that later operations act from the left.

Vectorization isomorphically maps an operator $\rho=\sum_{a,b}\rho_{ab}\ketbra{a}{b}$ to $\ket{\rho}\!\rangle=\sum_{a,b}\rho_{ab}\ket{a}\otimes\ket{b}^*$ in $\mathcal H\otimes\mathcal H^*$, i.e., $\mathcal{B}(\mathcal{H}) \cong \mathcal{H}\otimes\mathcal{H}^*$ \cite{JAMIOLKOWSKI1972275,CHOI1975285,Min2013}. The channel then acts through 
\begin{gather}\label{MatrixRep}
    \tilde{\mathcal E}=\sum_\gamma K_\gamma\otimes K_\gamma^*,\\
    \ket{\mathcal{E}(\rho)}\!\rangle = \tilde{\mathcal{E}} \ket{\rho}\!\rangle.
\end{gather}
In other words, a CPTP map can be expressed as a matrix acting on the doubled Hilbert space $\mathcal{H} \otimes \mathcal{H}^*$.
We call this generally non-Hermitian matrix $\tilde{\mathcal{E}}$ the Liouville matrix of the CPTP map $\mathcal{E}$ \cite{PhysRev.121.920,PhysRev.131.259,Wood2015}, and refer to the two factors of the doubled Hilbert space as the ket and bra spaces.

\subsection{Particle-number symmetry and Liouville sectors}
\label{sec:symmetry}
In order to introduce the topological invariant, we impose strong $U(1)$ symmetry on the CPTP map $\mathcal{E}$ \cite{Buca_2012,deGroot2022}. In other words, we assume that every Kraus operator commutes with the total particle number operator $N$:
\begin{equation}\label{StSym}
    \forall \gamma, \quad \left[ K_\gamma, N \right] = 0.
\end{equation}
The Hilbert space $\mathcal{H}$ of the system decomposes into the eigenspaces $\mathcal{H}_N$ of $N$, and we denote the projector onto $\mathcal{H}_N$ by $P_N$.
Due to the strong symmetry, the $U(1)$ charge is conserved independently in the ket and bra spaces:
\begin{align}
    \tilde{\mathcal{E}}_{N,N'}  & := \sum_{\gamma}^{} K_{\gamma,N} \otimes K_{\gamma,N'}^*, \\
    \tilde{\mathcal{E}} & = \bigoplus_{N,N'} \tilde{\mathcal{E}}_{N,N'},
\end{align}
where $K_{\gamma,N} := P_N K_\gamma P_N$. Physically, for a fixed particle number $N$, the channel is described by the diagonal block $\tilde{\mathcal{E}}_N := \tilde{\mathcal{E}}_{N,N}$, which is CPTP on $\mathcal{B}(\mathcal{H}_N)$.
The off-diagonal blocks $(N,N')$, which act on $\operatorname{Hom}(\mathcal{H}_{N'},\mathcal{H}_N)$, account for the inter-sector coherences.
In the matrix representation of Eq.~\eqref{MatrixRep}, the strong symmetry in Eq.~\eqref{StSym} is equivalent to either of the two commutation relations \cite{gopalakrishnan2026}
\begin{align}
    \left[ \tilde{\mathcal{E}}, N \otimes I \right] = 0, \label{StSymKet} \\
    \left[ \tilde{\mathcal{E}}, I \otimes N^* \right] = 0. \label{StSymBra}
\end{align}

Strong $U(1)$ symmetry is more restrictive than weak $U(1)$ symmetry
\begin{gather}
    \left[ \mathcal{E}, \mathcal{N} \right] = 0 \label{WeSym}, \quad
    \mathcal{N}(\rho) = \left[ N, \rho \right],
\end{gather}
because weak symmetry preserves only the charge difference $N - N'$ and it allows transitions between different $(N,N')$ sectors. This is easily confirmed by the fact that the weak symmetry in Eq.~\eqref{WeSym} is equivalent to $\left[ \tilde{\mathcal{E}}, N \otimes I - I \otimes N^* \right]=0$ \cite{gopalakrishnan2026}.

Physically, it is natural to define a topological invariant in each invariant sector $(N,N)$, as for non-Hermitian many-body Hamiltonians in Ref. \cite{Kawabata_2022}. The strong symmetry is therefore the appropriate assumption to discuss physically relevant topology.

\subsection{Topological invariant of many-body quantum feedback control}
\label{sec:invariant}
The topology of discrete quantum feedback control has so far been formulated for single-particle systems on the basis of the Bloch matrix of the CPTP map \cite{Nakagawa2025}. Here we introduce a topological invariant that is applicable to many-body systems.
Our starting point is flux insertion, a well-established method for defining topological invariants without relying on band theory \cite{PhysRevB.31.3372}.
The idea of flux insertion extends to non-Hermitian systems, where the point-gap topology is characterized by the winding number of the complex spectral flow induced by a $U(1)$ flux threading a one-dimensional ring \cite{Gong2018}, and this characterization is also applicable to many-body Hamiltonians \cite{Kawabata_2022}.
In particular, it was shown that the interacting Hatano--Nelson model exhibits an isolated spectral loop arising from the motion of particles bound by strong interactions \cite{Kawabata_2022}, and it has also been reported that collective excitations, such as doublon-holon excitations, can exhibit nontrivial point-gap topology and the NHSE in many-body systems \cite{Kim2024}. These results suggest that collective many-body dynamics can be described by the framework of non-Hermitian topology.

Applying flux insertion to quantum feedback control, however, involves two issues that are absent for non-Hermitian Hamiltonians. The first concerns how a flux should be introduced into a CPTP map, which acts on both the ket and bra spaces. A physical flux enters the two spaces simultaneously, which corresponds to a twist associated with the weak $U(1)$ symmetry in Eq.~\eqref{WeSym}. As shown in Sec.~\ref{sec:single-bloch}, however, the phases associated with the center-of-mass motion then cancel between the two spaces, and the spectral flow that gives the single-particle Bloch winding \cite{Nakagawa2025} does not arise. The second issue is that, unlike the generators of continuous-time evolution, a CPTP map describes the full evolution over a feedback cycle without resolving the individual paths. Consequently, even a specified set of Kraus operators at zero flux does not uniquely determine the flux-dependent map. As described below, we resolve the first issue by inserting the flux only into the ket space, and the second by defining the flux insertion at the level of the underlying feedback protocol rather than the CPTP map itself.

The one-sided flux insertion is made possible by the strong $U(1)$ symmetry in Eqs.~\eqref{StSymKet} and \eqref{StSymBra}, which allows us to insert a flux in the ket space independently of the bra space. To define this insertion for a given feedback protocol, we additionally assume that each measurement operator can be expressed as a product of local particle-number-conserving operators, and that each conditional feedback Hamiltonian is a sum of local particle-number-conserving terms. Each local factor and Hamiltonian term is supported on an interval whose length is bounded independently of the system size $L$. We note that the full measurement operator may nevertheless act on all sites.

We introduce a gauge field $A_{j,j+1}$ with total flux $\phi=\sum_j A_{j,j+1}$ modulo $2\pi$. 
Let $O_I$ denote a local factor of a measurement operator or a local Hamiltonian term supported on an interval $I$.
We can choose $\theta_j$ satisfying $\theta_{j+1}-\theta_j=A_{j,j+1}$ on the interval $I$ and define the Peierls coupling by
\begin{gather}
 O_I[A]=G_{\theta,I}O_I[0]G_{\theta,I}^{-1},
 \label{eq:local-peierls}\\
 G_{\theta,I}=\exp\left(i\sum_{j\in I}\theta_j n_j\right).
\end{gather}
An additive constant in $\theta_j$ drops out of Eq.~\eqref{eq:local-peierls} because $O_I$ conserves particle number on $I$.

In the uniform gauge $A_{j,j+1}=\phi/L$, a rightward hop acquires a phase $e^{i\phi/L}$, while occupation measurements are unaffected. The resulting flux-dependent Kraus operators and the one-sided Liouville matrix are
\begin{gather}
    \tilde{\mathcal{E}}_N(\phi) = \sum_{\gamma}^{} K_{\gamma,N}(\phi) \otimes K_{\gamma,N}(0)^*,\label{eq:one-sided-flux}\\
    K_{\gamma,N}(\phi) = P_N\left[\overleftarrow{\prod_{i=1}^{n}} e^{-iH_{\gamma_i}^{(i)}(\phi)\tau_i}M_{m_i|\gamma_{i-1}}^{(i)}(\phi)\right]P_N.
\end{gather}
At $\phi=0$, the one-sided matrix coincides with the Liouville matrix of the physical channel, but generally does not represent a CPTP map at nonzero flux. The one-sided flux should therefore be regarded as a theoretical probe of the physical channel at $\phi=0$ rather than a physically implementable operation; we return to this point in Sec.~\ref{sec:conclusion}.

A gauge transformation acts by unitary conjugation on the ket branch, so fields with the same total flux modulo $2\pi$ give the same characteristic determinant. The determinant therefore traces a closed path over one flux cycle. We define the spectral winding about $\xi_{\mathrm{PG}}\in\mathbb C$ by
\begin{equation}\label{eq:many-body-winding}
    W_N (\xi_\text{PG}) = \frac{1}{2\pi i}\int_{0}^{2\pi} \dd{\phi}\,
    \partial_\phi\log\det\left[\tilde{\mathcal E}_N(\phi)-\xi_{\mathrm{PG}}I\right].
\end{equation}
This integer is well defined even in the presence of many-body effects, provided that the point gap remains open, namely $\det[\tilde{\mathcal E}_N(\phi)-\xi_{\mathrm{PG}}I]\ne0$ for every $\phi$.

The flux can also be inserted only in the bra space because of the two commutation relations in Eqs.~\eqref{StSymKet},\eqref{StSymBra}. However, the two windings obey $W_N^{\mathrm{bra}}(\xi)=-W_N^{\mathrm{ket}}(\xi^*)$ and thus carry the same information. Therefore it suffices to consider the ket-only flux.

The sign of the winding reflects the direction of particle transport. For instance, moving a measured particle one site to the right in every cycle gives $W_1(\xi)=1$ for $0<|\xi|<1$, and spatial reflection of the protocol reverses the sign. A nonzero winding is associated with robust directed transport in single-particle feedback control \cite{Nakagawa2025} and classical stochastic processes \cite{Nakagawa2026}, since it cannot change under continuous deformations of the protocol unless the point gap closes.

Equation~\eqref{eq:many-body-winding}, together with the flux insertion defined above at the level of the feedback protocol, provides a topological invariant of many-body quantum feedback control, which is the central result of this section. One-sided flux insertion in the Liouville representation has also been employed in several studies of Lindbladians \cite{Yoshida2020Liouvillian,Kawabata_2024,Hamanaka2023Liouvillian,Sambhare2026}, which are generators of continuous-time evolution. In contrast, as noted above, CPTP maps describing discrete-time evolution do not distinguish different paths in one cycle, so that even protocols with identical Kraus operators at zero flux can have different winding numbers (see Appendix~\ref{app:protocol-flux}). The winding number in Eq.~\eqref{eq:many-body-winding} thus characterizes a specified feedback protocol rather than the CPTP map alone.

A further issue specific to many-body systems is the stability of the spectral winding against an increase in the system size.
Typically, the number of many-body spectral loops increases with the system size for particle number $N\geq2$.
These loops may become dense in the limit $L\to\infty$, causing point gaps that are open at finite sizes to close and making the corresponding topological invariants ill-defined. Moreover, even when a point gap remains open, the winding number can grow with the system size. Such behavior also occurs in non-Hermitian many-body Hamiltonians, where, however, interparticle interactions can generate isolated spectral loops that remain stable in the limit $L\to\infty$ \cite{Kawabata_2022}. It is therefore important to identify mechanisms by which quantum feedback control can generate spectral loops that remain stable as the system size increases. In particular, a loop associated with the dynamics of a quasiparticle induced by many-body feedback can retain its structure even when the remaining spectrum closes the point gap of the full channel. In Secs.~\ref{sec:two-particle} and \ref{sec:half-filling}, we examine such loops in concrete models and characterize the associated dynamics in terms of their point-gap topology.

\subsection{Equivalence to the conventional definition for \texorpdfstring{$N=1$}{N=1}}
\label{sec:single-bloch}
For a translation-invariant single-particle system, we show how the local Peierls construction is related to the Bloch winding introduced in Ref. \cite{Nakagawa2025}. Here translational invariance means the weak symmetry
\begin{equation*}
 [\tilde{\mathcal E}_1,T\otimes T^*]=0,
 \qquad T\ket{j,a}=\ket{j+1,a}.
\end{equation*}
Equivalently, the channel obeys $\mathcal E(T\rho T^\dagger)=T\mathcal E(\rho)T^\dagger$ on single-particle operators. 
We label the doubled-space basis by $\ket{j,a}\otimes\ket{j+r,b}^*$, where $a,b$ denote internal degrees of freedom and $r$ is the relative coordinate. Fourier transformation of the common position $j$ gives the Bloch matrix
\begin{equation}
    X(k)=\sum_{\ell}X^{(\ell)}e^{-ik\ell}.
\end{equation}
The columns of $X^{(\ell)}$ are labeled by the initial relative coordinate and internal indices $(r,a,b)$, and the rows by the final ones $(r',a',b')$. Its matrix elements at zero flux are defined by
\begin{align*}
 [X^{(\ell)}]_{(r',a',b'),(r,a,b)}
 &=\sum_\gamma\bra{j+\ell,a'}K_{\gamma,1}(0)\ket{j,a}
 \\[-1mm]
 &\times\bigl[\bra{j+\ell+r',b'}K_{\gamma,1}(0)
 \ket{j+r,b}\bigr]^{*}.
\end{align*}
The weak symmetry above makes the sum over $\gamma$ independent of $j$. For Kraus operators with finite spatial support and finite displacement range independent of $L$, the nonzero spectrum is captured by a finite matrix $X_{\mathrm{trunc}}(k)$ acting on the relevant relative coordinates, as in Ref.~\cite{Nakagawa2025}. The omitted modes have zero eigenvalue.

On the infinite lattice, a uniform vector potential is a pure gauge. Equation~\eqref{eq:local-peierls} therefore gives
\begin{align*}
 \bra{j+\ell,a'}K_{\gamma,1}(\phi)\ket{j,a}=e^{i\ell\phi/L}
 \bra{j+\ell,a'}K_{\gamma,1}(0)\ket{j,a}.
\end{align*}
Since $\ell$ is the displacement of the common position $j$, its phase shifts the conjugate Bloch momentum:
\begin{equation*}
 \sum_\ell X^{(\ell)}e^{-ik\ell}e^{i\ell\phi/L}=X(k-\phi/L).
\end{equation*}
Varying the flux thus moves each momentum block along the original Bloch spectrum. This momentum shift arises because the bra space remains at zero flux.

During one flux cycle the shifted momenta $k_n-\phi/L$, with $k_n=2\pi n/L$, together pass through the Brillouin zone once in the negative direction.
For a sufficiently large system where the influence of the paths that wind around the ring is sufficiently small, the flux winding is $W_1(\xi)=-w(\xi)$, where
\begin{equation}
 w(\xi)=\frac{1}{2\pi i}\int_0^{2\pi}\!dk\,
 \partial_k\log\det[X_{\mathrm{trunc}}(k)-\xi I].
\end{equation}

Inserting the same flux in both spaces instead gives $\sum_\gamma K_{\gamma,1}(\phi)\otimes K_{\gamma,1}(\phi)^*$. Since the bra displacement is $\ell+r'-r$, complex conjugation gives the combined phase
\begin{equation*}
 e^{i\ell\phi/L}e^{-i(\ell+r'-r)\phi/L}
 =e^{-i(r'-r)\phi/L}.
\end{equation*}
The phases associated with the common displacement $\ell$ thus cancel. The remaining phase depends only on the initial and final relative coordinates and amounts to a change of basis:
\begin{gather*}
 X_{\mathrm{both}}(k,\phi)=D_\phi X(k)D_\phi^{-1},\\
 D_\phi\ket{r,a,b}=e^{-ir\phi/L}\ket{r,a,b}.
\end{gather*}
In the infinite-lattice limit, flux insertion into both spaces leaves the Bloch eigenvalues unchanged and produces no momentum shift. One-sided flux insertion avoids this cancellation and thereby recovers the Bloch winding.

\section{Two-Particle Chiral Maxwell's Demon}
\label{sec:two-particle}

As the first example of a many-body chiral Maxwell's demon, we consider two spinless fermions on a one-dimensional lattice. Our model is motivated by the chiral Maxwell's demon introduced in Ref.~\cite{Nakagawa2025}. The feedback depends on the measured distance of the particles and produces a propagating pair mode. We show that this mode traces a spectral loop that remains finite as $L$ increases, providing a simple example of quasiparticle topology generated by many-body feedback.

\subsection{Feedback protocol and spectral reduction}

Consider a one-dimensional lattice with $L$ sites labeled by $j=0,\ldots,L-1$. At each feedback control cycle, we first measure all site occupations, and change the feedback Hamiltonian according to the result $m$. The measurement operator, Kraus operator, and feedback Hamiltonian are given by
\begin{gather}
 M_m=\ket{m}\bra{m},\qquad K_m(\phi)=e^{-iH_m(\phi)\tau}M_m,\\
 H_m(\phi)=J\sum_j\left(e^{i\phi/L}c_{j+1}^\dagger c_j+\mathrm{H.c.}\right)+V\sum_{b\in B_m}n_b,
 \label{eq:lattice-feedback-H}
\end{gather}
where $n_j=c_j^\dagger c_j$, $c_{j+L}=c_j$, and $B_m$ is the set of barrier sites determined by the measurement outcome. The barriers remain fixed during the time interval $\tau$ and are updated after the next measurement. Every conditional Hamiltonian is quadratic and conserves particle number, so the CPTP map of the cycle respects strong $U(1)$ symmetry in Eq.~\eqref{StSym}. We therefore consider the topology of the $(2,2)$ sector $\tilde{\mathcal{E}}_{2}$. Many-body effects arise from particle exclusion and configuration-dependent feedback, even in the absence of explicit interaction terms in the Hamiltonian.

Although $M_m$ acts on the whole ring, it is a product of on-site projectors,
\begin{equation}
 M_m=\prod_{j=0}^{L-1}n_j^{m_j}(1-n_j)^{1-m_j},
 \label{eq:occupation-measurement-product}
\end{equation}
where $m_j\in\{0,1\}$ is the measured occupation of site $j$. Each factor $n_j^{m_j}(1-n_j)^{1-m_j}$ is the projector for outcome $m_j$ at site $j$. Each local factor is invariant under Eq.~\eqref{eq:local-peierls}. The flux therefore enters only through the hopping terms in Eq.~\eqref{eq:lattice-feedback-H}.

\begin{figure}
    \centering
    \includegraphics[width=0.48\linewidth]{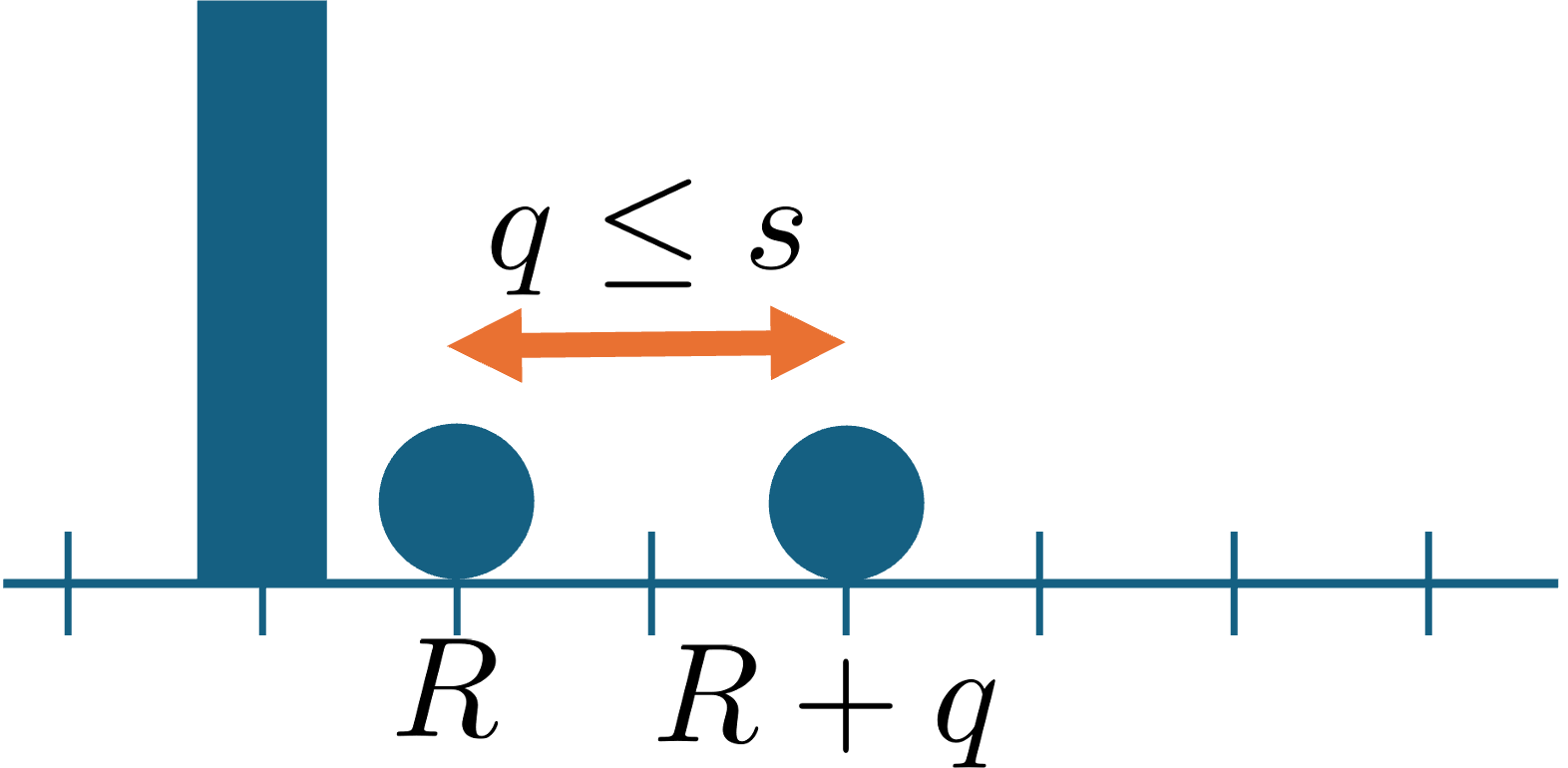}\hfill
    \includegraphics[width=0.48\linewidth]{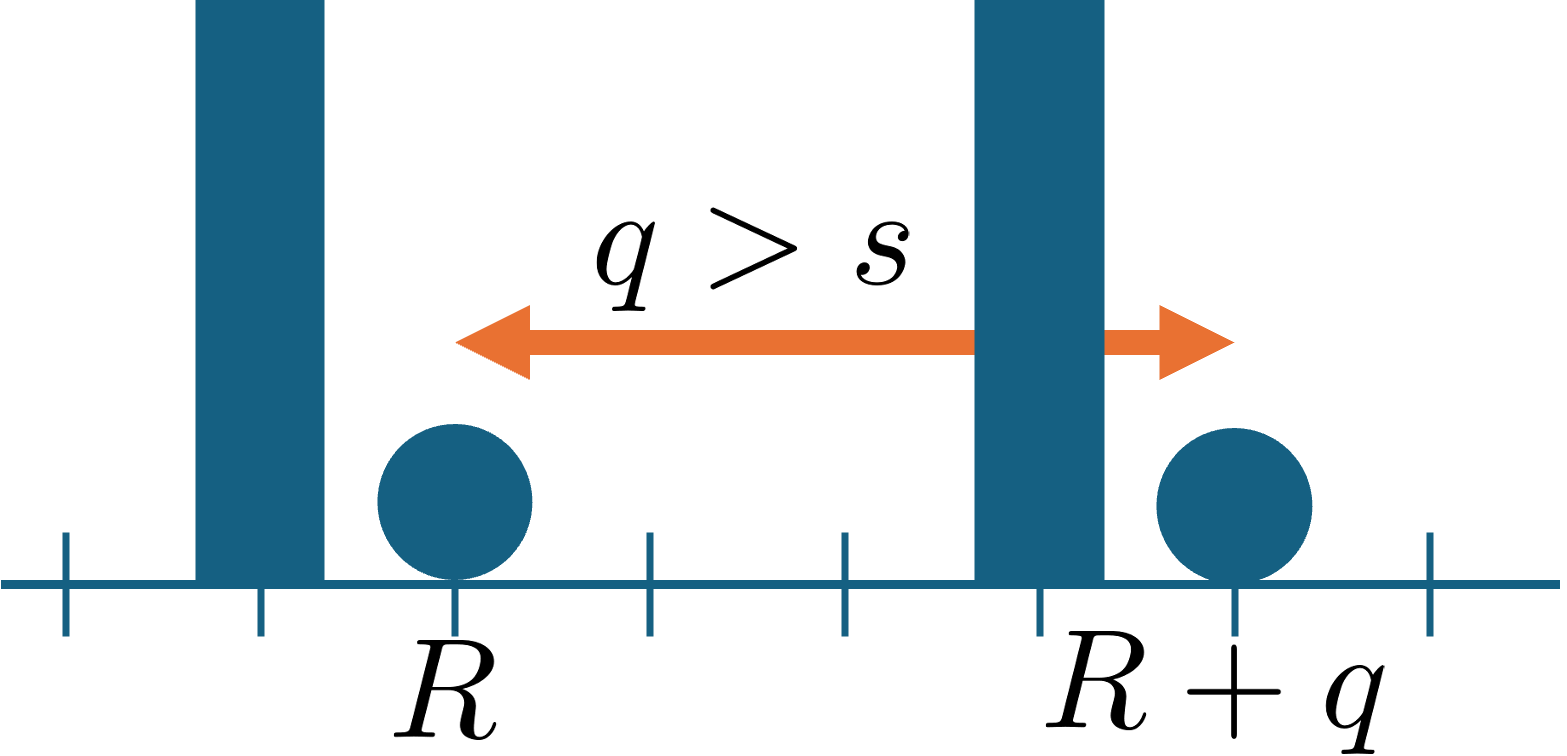}
    \caption{Schematic of the distance-dependent two-particle feedback. For $q\leq s$ (left), a single barrier is placed to the left of the pair; for $q>s$ (right), a barrier is placed to the left of each particle, as specified in Eq.~\eqref{n2:barriers}.}
    \label{fig:n2-protocol}
\end{figure}

Write the two occupied sites as $R$ and $R+q$ modulo $L$, where $1\leq q\leq L/2$ is the shorter separation around the ring. The corresponding state is $\ket{R,q}=c_R^\dagger c_{R+q}^\dagger\ket{\mathrm{vac}}$. For $s=0,1,2$ and $L>2s+1$, we choose
\begin{equation}
 B_{R,q}^{(s)}=\begin{cases}
 \{R-1\},&1\leq q\leq s,\\
 \{R-1,R+q-1\},&s<q\leq L/2.
 \end{cases}
 \label{n2:barriers}
\end{equation}
As illustrated in Fig.~\ref{fig:n2-protocol}, nearby particles with distance $q \leq s$ share one barrier behind the left particle, while a separate barrier is placed immediately to the left of each well-separated particle. For $s=0$, only the second case applies, and the single-particle rule is applied to both particles regardless of their separation. 

Complete occupation measurements permit an exact reduction of the spectral calculation. With $D_N=\binom{L}{N}$ and $U_m(\phi)=e^{-iH_m(\phi)\tau}$, define the $D_N\times D_N$ matrix
\begin{equation}
 [T_N(\phi)]_{nm}
 =\bra{n}U_m(\phi)\ket{m}
  \bra{n}U_m(0)\ket{m}^{*}.
 \label{eq:configuration-reduction}
\end{equation}
Its nonzero eigenvalues coincide with those of $\tilde{\mathcal E}_N(\phi)$. The latter contains $D_N^2-D_N$ zero eigenvalues, so both matrices give the same winding for $\xi_{\mathrm{PG}}\ne0$. At zero flux, $T_N:=T_N(0)$ is the transition matrix of the measured configurations. We also use this reduction in Sec.~\ref{sec:half-filling}. Its derivation and the relation between its eigenvectors and channel eigenoperators are given in Appendix~\ref{app:configuration-reduction}.

Translating the initial and final configurations together leaves each matrix element of $T_2(\phi)$ unchanged. Their origins $R$ and $R'$ therefore enter only through the displacement $\ell=R'-R$. Fourier transformation in $R$ gives one block acting on the separation $q$ for each momentum $k_n=2\pi n/L$, with $n=0,\ldots,L-1$. For $L=2Q+1$, the block entries are
\begin{equation}
 [X_{s,L}(k_n,\phi)]_{q'q}
 =\sum_{\ell=-Q}^{Q}e^{-ik_n\ell}
 [T_2(\phi)]_{(\ell,q'),(0,q)},
 \label{n2:finite-blocks}
\end{equation}
with $q,q'=1,\ldots,Q$. Together the $L$ blocks give the full spectrum of $T_2(\phi)$, including multiplicities, for any $V$ and $\phi$. For even $L$ and $q=L/2$, the origins $R$ and $R+L/2$ label the same occupation configuration, so it suffices to take $0\leq R<L/2$. Its Fourier component can be nonzero only if $e^{-ik_nL/2}=1$, which requires even $n$ (see Appendix~\ref{app:n2-flux-bound}).

\subsection{Formation of pair loops}

\begin{figure*}[!t]
 \centering
 \includegraphics[width=\textwidth]{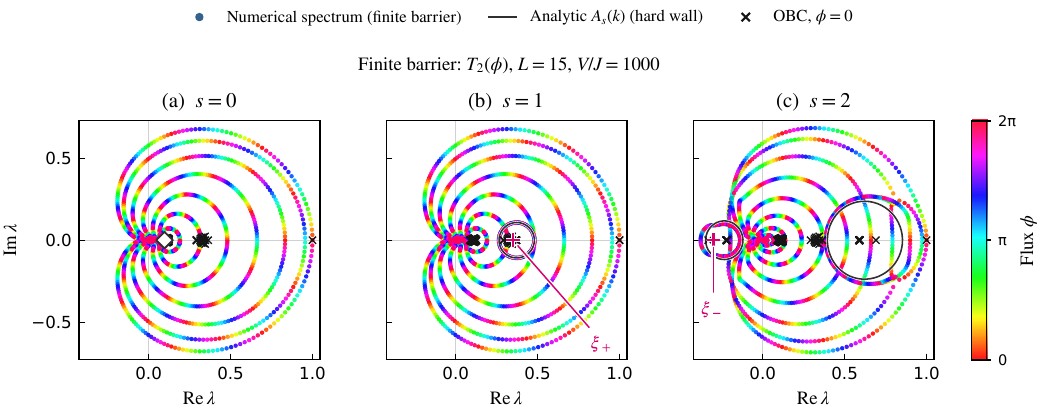}
 \caption{Finite-barrier eigenvalue spectra of the two-particle configuration matrix $T_2(\phi)$ at $L=15$, $V/J=1000$, and $J\tau=1$ for (a) $s=0$, (b) $s=1$, and (c) $s=2$.
 Colored points show all $D_2=\binom{15}{2}=105$ PBC eigenvalues at each of 21 uniformly spaced fluxes $\phi\in[0,2\pi)$, with color denoting $\phi$.
 Black crosses show the complete zero-flux OBC spectrum.
 The dark-gray diamond and thin solid curves show the analytical hard-wall close-pair spectra $a_0$, $a_1(k)$, and $\operatorname{spec}A_2(k)$, respectively.
 The magenta plus signs mark the reference points $\xi_+=0.35$ in (b) and $\xi_-=-0.3$ in (c).
 The matrix elements are evaluated in double precision, and the PBC and OBC matrices are diagonalized in double-precision and 50-digit arithmetic, respectively.
 The higher precision is required because the OBC matrix is strongly nonnormal, which makes its eigenvalues highly sensitive to rounding errors \cite{Trefethen2005,Nakai2024,Feng2025}. Its eigenvalue condition numbers \cite{Wilkinson1965,Trefethen2005} reach about $10^{33}$, whereas those of the PBC matrices are below $500$.
 The OBC eigenvalues shown are numerically stable: recalculating both the matrix elements and the eigenvalues with 100 and 200 digits changes them by less than $10^{-12}$.
 Their small imaginary parts ($\max|\operatorname{Im}\lambda|\simeq0.023$) are therefore a genuine finite-$V$ effect. In the hard-wall limit $V/J\to\infty$, the OBC spectrum is exactly real (see Appendix~\ref{app:n2-nonbloch}).}
 \label{fig:n2-finite-spectra}
\end{figure*}

Figure~\ref{fig:n2-finite-spectra} compares the configuration spectra of $T_2(\phi)$ for $s=0,1,2$ in the strong-barrier regime. A loop with positive real part appears for $s=1$, and an additional loop with negative real part appears for $s=2$.
As we show below, these loops originate from the dynamics of two particles at short distances, and we refer to them as pair loops.

We analyze the pair loops using $X_s(k)$ at $\phi=0$ obtained by taking $V/J\to\infty$ and then $L\to\infty$:
\begin{equation}
 [X_s(k)]_{q'q}=\sum_\ell p^{(\ell)}_{q'\leftarrow q}e^{-ik\ell},
 \label{n2:bloch}
\end{equation}
where $p^{(\ell)}_{q'\leftarrow q}$ is the transition probability from $(R,q)$ to $(R+\ell,q')$ (see Appendix~\ref{app:n2-kernels}).

To distinguish the internal pair dynamics from scattering, we separate the relative coordinates into $1\leq q\leq d_s$ and $q>d_s$, where $d_s=\max(1,s)$, and write
\begin{equation}
 X_s(k)=
 \begin{pmatrix}
 A_s(k)&B_s(k)\\
 C_s(k)&D_s(k)
 \end{pmatrix}.
 \label{n2:block}
\end{equation}
Rows label final configurations and columns label initial configurations. Thus, $A_s$ describes transitions within the close-pair region, $D_s$ describes transitions within the scattering region, $C_s$ describes escape from the pair region, and $B_s$ describes return from scattering. The close-pair block has dimension $d_s$, so it contains the adjacent configuration even for $s=0$.

For $s=0,1$, a scattering configuration has $q\geq2$ and places a barrier immediately to the left of each particle. In the hard-wall limit, once the particles get into the scattering region, they remain in different areas separated by a barrier and cannot become adjacent again. Consequently, $B_0(k)=B_1(k)=0$. Although the pair can decay into the scattering region through $C_s$, its close-pair component evolves under $A_s$, whose eigenvalues belong to the spectrum of $X_s(k)$. The spectral loops are therefore determined exactly by the scalar blocks $A_0(k)=a_0$ and $A_1(k)=a_1(k)$, without a return correction from the scattering sector.
Finite barriers generally permit additional return processes, but their effect is negligible for sufficiently large $V/J$.

For $s=0$, the adjacent-pair contribution $a_0$ is independent of $k$ and therefore produces no pair loop. For $s=1$, an adjacent pair can move together during a cycle and generates the scalar curve (Fig. \ref{fig:n2-finite-spectra}(b))
\begin{equation}\label{n2:a1}
 a_1(k)=\sum_{\ell\geq0}p^{(\ell)}_{1\leftarrow1}e^{-ik\ell}.
\end{equation}

The triangular structure in Eq.~\eqref{n2:block} implies that the adjacent-pair component is multiplied by $a_1(k)$ in each feedback cycle, irrespective of the scattering modes. We interpret the winding of this curve as the topology of a feedback-induced adjacent-pair quasiparticle that describes the collective propagation of the surviving pair component. The curve winds clockwise once around a reference point $\xi_+$ in its interior (e.g., $\xi_+=0.35$ at $J\tau=1$), which corresponds to the flux winding $W_{\mathrm{pair}}^{\mathrm{quot}}(\xi_+)=2$ in the convention of Eq.~\eqref{n2:pair-winding} below. The scattering continuum can nevertheless enter the interior of the curve and touch it, so that the full-channel point gap at $\xi_+$ closes as $L\to\infty$. Even then, the pair loop remains well defined, because it is determined by the autonomous evolution of the adjacent-pair component and does not require a gap from the scattering continuum.

For $s=2$, the one-barrier region includes both $q=1$ and $q=2$. At $J\tau=1$, the internal matrix $A_2(0)$ has a negative eigenvalue whose eigenvector has opposite signs in the two short-distance components. This internal mode, together with directional pair propagation, produces the loop of $A_2(k)$ with negative real part.

In this case, scattering configurations can return to the pair region. For example, a separation $q=3$ becomes $q'=2$ when the rear particle moves forward by one site and the front particle stays in place. This process does not require crossing a barrier and has nonzero probability at generic feedback durations. The final configuration lies in the close-pair region, so $B_2(k)\ne0$ even in the hard-wall limit. 

Leakage through $C_2$ followed by return through $B_2$ gives the effective pair matrix
\begin{align}
 A_{2,\mathrm{eff}}(k,z)&=A_2(k)+B_2(k)[zI-D_2(k)]^{-1}C_2(k),
 \label{n2:pair-effective}
\end{align}
defined for $z\notin\operatorname{spec}D_2(k)$. The pair eigenvalues satisfy $A_{2,\mathrm{eff}}(k,z)r_{\mathrm{pair}}=z r_{\mathrm{pair}}$. Although $A_2(k)$ determines the approximate shape of the pair loop, excursions into the scattering region produce a finite, momentum-dependent shift. This correction persists even for impenetrable barriers and is accounted for by diagonalizing the full $X_2(k)$.

Here, although the channel itself is linear, coupling to the scattering sector makes the pair eigenvalue problem nonlinear in $z$.
Non-Bloch band theory has recently been extended to such nonlinear eigenvalue problems in finite-range systems to determine their open-boundary bulk spectra \cite{OtsukaYokomizo2026}.
In our model, however, the particles can hop arbitrarily far and re-form a pair, giving rise to long-range effective couplings.
Moreover, imposing OBCs on the conditional Hamiltonians yields a transition matrix different from that obtained by simply removing boundary-crossing elements from its PBC counterpart. These features make the applicability of non-Bloch band theory nontrivial. Nevertheless, in the hard-wall limit $V\to\infty$, the block-triangular structure of the transition matrix allows us to derive the real spectrum of the open-chain transition matrix exactly (see Appendix~\ref{app:n2-nonbloch}).

Figure~\ref{fig:n2-localized-pair} compares the negative pair branches of $A_2(k)$ and the full $X_2(k)$ on the infinite lattice in the hard-wall limit at $J\tau=1$. The full loop winds clockwise once around $\xi_-=-0.3$, giving Bloch winding $-1$, and the corresponding right eigenvector remains localized in relative distance. The localization profiles and finite-size comparison are presented in Appendix~\ref{app:n2-localized-pair}.

\begin{figure}[tbp]
 \centering
 \includegraphics[width=0.75\linewidth]{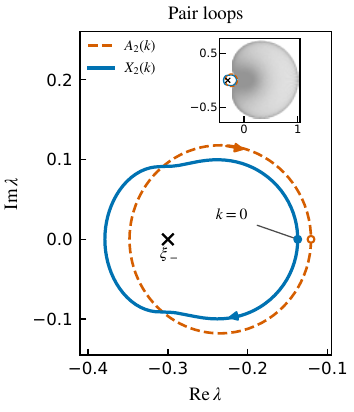}
 \caption{Negative pair loop for $s=2$ in the hard-wall limit at $J\tau=1$. The negative pair branches of the close-pair block $A_2(k)$ (orange dashed) and the full relative-coordinate matrix $X_2(k)$ (blue solid) with $q_{\max}=60$ are shown together with the reference point $\xi_-=-0.3$.
 The inset shows the same loops together with the scattering continua (gray).
 The matrices are diagonalized in double precision at 241 momenta with displacements up to $\ell=30$. 
 }
 \label{fig:n2-localized-pair}
\end{figure}

The one-sided flux couples to the total displacement of the two particles.
On the infinite lattice, a transition $(R,q)\to(R+\ell,q')$ carries displacement $2\ell+q'-q$. After a phase rotation of the relative coordinate, the flux therefore shifts the pair momentum as $k\to k-2\phi/L$. When all momenta $k_n=2\pi n/L$ are included, one flux cycle covers the Brillouin zone twice in the negative direction.
For the clockwise loop with Bloch winding $\nu_{\mathrm{pair}}=-1$, this gives
\begin{equation}
 W_{\mathrm{pair}}=-2\nu_{\mathrm{pair}}=2.
 \label{n2:pair-winding}
\end{equation}
The factor of two reflects the particle number carried by the pair.
A direct finite-ring calculation of the full configuration matrix at $L=15$, $V/J=1000$, and $J\tau=1$ also gives $W_2(\xi_-)=2$.
The finite-ring correction and its error bounds are given in Appendices~\ref{app:n2-localized-pair} and \ref{app:n2-flux-bound}.

The positive sign reflects the rightward motion of the pair (see also Appendix~\ref{app:configuration-reduction}). The winding thus signals robust directed transport \cite{Nakagawa2025,Nakagawa2026} of a pair formed by the feedback.

The pair loops and the winding $W_2(\xi_-)=2$ are also robust against a finite barrier height. As seen in Figs.~\ref{fig:n2-finite-spectra} and \ref{fig:n2-finite-flux}, the pair eigenvalues at large but finite $V/J$ almost coincide with the hard-wall loops.

The escape and return processes also determine how the eigenvectors on the pair loops in Fig.~\ref{fig:n2-finite-spectra} are distributed over the particle distance, since the scattering components of a right eigenvector are generated from its close-pair components by the escape block $C_s$, and those of a left eigenvector by the return block $B_s$. For $s=1$, where an adjacent pair separates with a large probability in each cycle and cannot re-form ($B_1=0$), the right eigenvectors are dominated by the scattering configurations into which the pair decays, whereas the left eigenvectors are supported on the adjacent configurations. For $s=2$, in contrast, the two particles leave the close-pair region only with a small probability, so that the right eigenvectors on the loop with negative real part are concentrated in this region, while the return through $B_2$ gives the left eigenvectors a larger scattering component (see Appendix~\ref{app:n2-weights}).

The dependence of the close-pair point-gap topology on the feedback duration is analyzed in Appendix~\ref{app:n2-transitions}.

\subsection{Boundary accumulation}
A prominent feature of non-Hermitian operators is that their spectrum and eigenmodes are extremely sensitive to the boundary condition; an extensive number of bulk eigenmodes that are delocalized under periodic boundary condition (PBC) become exponentially localized at the boundary under open boundary condition (OBC).
This exponential boundary accumulation of the bulk eigenmodes under OBC accompanied by a drastic change in the spectrum is called the non-Hermitian skin effect (NHSE) \cite{Yao2018,Martinez2018,Okuma2020,Hatano1996}.

For single-particle non-Hermitian Hamiltonians, non-Bloch band theory and biorthogonal approaches have clarified bulk--boundary correspondences \cite{Yao2018,PhysRevLett.121.026808}. In one dimension, point-gap topology of the PBC bulk spectrum governs the emergence of skin modes under OBCs \cite{Okuma2020,Zhang2020}. Many-body non-Hermitian Hamiltonians also exhibit skin effects, and topological descriptions of collective excitations have been developed in specific models \cite{Kawabata_2022,Kim2024}. More general diagnostics based on eigenstate accumulation and enhanced nonnormality, as well as multifractality in the many-body Hilbert space, have also been proposed \cite{Shimomura2024,Hamanaka2025}. These advances, however, do not yet establish a general bulk--boundary correspondence or a unified bulk topological diagnostic for the many-body skin effect.

Skin localization has also been demonstrated in quantum feedback control \cite{Nakagawa2025}. 
Here, an additional issue is that physical OBCs must be imposed at the level of the measurement and feedback Hamiltonians, which reconstruct the matrix elements near the boundaries; simply removing boundary-crossing matrix elements from the periodic Liouville matrix does not even guarantee the complete positivity and trace preservation of the resulting map.
Consequently, the standard proofs of the bulk--boundary correspondence for non-Hermitian Hamiltonians cannot be applied directly; a general correspondence incorporating the CPTP constraints remains to be established \cite{Nakagawa2025}. The boundary accumulation studied below should therefore be distinguished from a proof of such a correspondence for the many-body winding.

\begin{figure*}[!t]
 \centering
 \includegraphics[width=\textwidth]{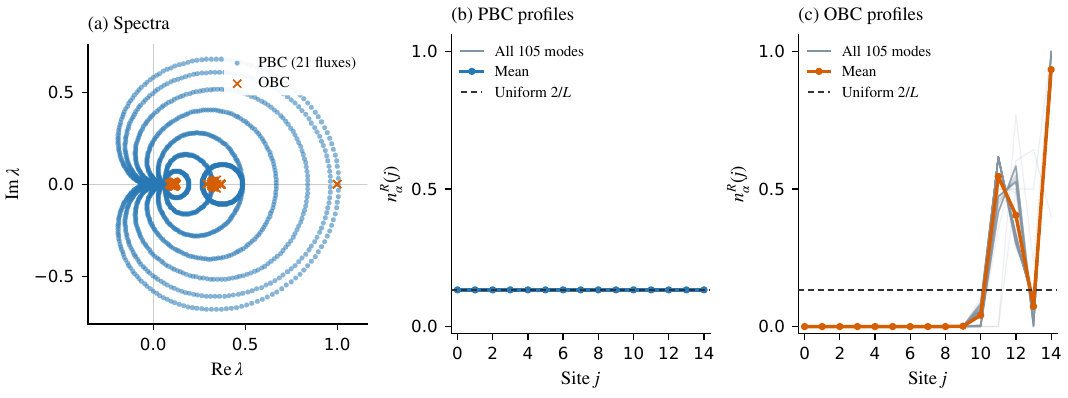}
 \caption{Boundary accumulation of two-particle right modes for $s=1$, $L=15$, $V/J=1000$, and $J\tau=1$.
 (a) PBC spectra of $T_2(\phi)$ at 21 uniformly spaced fluxes $\phi\in[0,2\pi)$ and the OBC spectrum at zero flux.
 (b),(c) Site profiles $n_\alpha^R(j)=\sum_{m:j\in m}|r_\alpha(m)|^2/\sum_m|r_\alpha(m)|^2$ of all 105 right modes at zero flux, for PBC and OBC, respectively.
 Thin curves show individual modes, thick curves show their arithmetic mean, and dashed lines show the uniform distribution $2/L$.
 The OBC profiles concentrate near the right end.
 As in Fig.~\ref{fig:n2-finite-spectra}, the PBC and OBC matrices are diagonalized in double-precision and 50-digit arithmetic, respectively. Recalculating the OBC matrix and its eigenvectors with 200 digits changes the profiles in (c) by less than $10^{-9}$.}
 \label{fig:n2-skin}
\end{figure*}

Under OBCs, we apply the same rule using the ordinary separation $y-x$ of positions $x<y$, and omit barriers outside the chain. The periodic loops are replaced by strongly deformed open-boundary spectra [Fig.~\ref{fig:n2-finite-spectra}]. Figure~\ref{fig:n2-skin} examines this boundary dependence for $s=1$, $L=15$, $V/J=1000$, and $J\tau=1$. Besides the change of spectrum in panel (a), the right-mode profiles become concentrated near the right end, consistent with the direction of the feedback [panels (b),(c)]. Here $r_\alpha(m)$ denotes the component of the right eigenvector of the configuration matrix with eigenvalue $\lambda_\alpha$ on the configuration $m$, where $\alpha$ labels the eigenmode, and the site profile is $\sum_{m:j\in m}|r_\alpha(m)|^2/\sum_m|r_\alpha(m)|^2$, whose sum over sites is two. It measures localization of the channel's diagonal mode components. Together with the drastic change of spectrum under PBC and OBC, these profiles provide finite-size numerical evidence of the NHSE. 

\section{Feedback Near Half Filling}
\label{sec:half-filling}

In Sec.~\ref{sec:two-particle}, we showed that point-gap topology can characterize collective motion at fixed particle number $N=2$. 
As the particle number grows, however, the many-body spectrum becomes increasingly complicated, making it harder to identify such collective motion directly from the spectrum. In particular, the thermodynamic limit requires a finite particle density, which may seem to prevent one from extracting physical properties from point-gap topology.
In this section, we present an example in which point-gap topology can indeed characterize the dynamics under feedback control even at finite density; we consider a model near half filling and show that the dynamics of mobile defects can be characterized by point-gap topology.

\subsection{Occupation-dependent barriers}
\begin{figure}[tbp]
 \centering
 \includegraphics[width=0.7\linewidth]{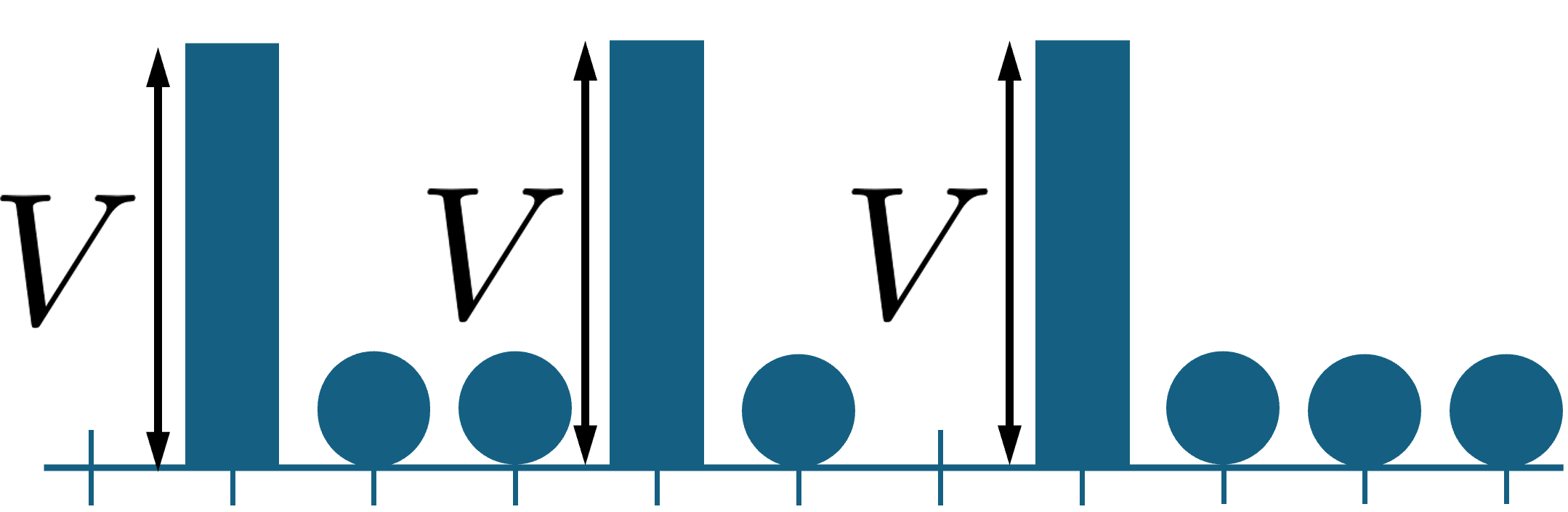}
 \caption{Schematic of occupation-dependent feedback near half filling. A segment of the chain after occupation measurement. Circles denote particles, and vertical bars denote barriers placed at empty sites immediately to the left of occupied clusters, according to Eq.~\eqref{half:rule}.}
 \label{fig:half-filled-protocol}
\end{figure}

On a periodic chain of spinless fermions, we measure all site occupations and place a barrier at every empty site immediately to the left of an occupied site. For a measurement outcome $m=(m_0,\ldots,m_{L-1})$, the conditional Hamiltonian is
\begin{align}
 H_m&=J\sum_{j=0}^{L-1}(c_{j+1}^\dag c_j+c_j^\dag c_{j+1})
       +V\sum_j b_j(m)n_j,\notag\\
 b_j(m)&=(1-m_j)m_{j+1},
 \label{half:rule}
\end{align}
where indices are understood modulo $L$ and $m_i = 0$ and $1$ indicate that site $i$ is empty and occupied, respectively. Figure~\ref{fig:half-filled-protocol} illustrates this barrier rule. We calculate the nonzero channel spectrum from $T_N(\phi)$ in Eq.~\eqref{eq:configuration-reduction}. Unless otherwise stated, we work in the hard-wall limit, in which particles cannot hop across a barrier.

The barrier number
\begin{equation}
 M(m)=\sum_j(1-m_j)m_{j+1}
 \label{half:clusters}
\end{equation}
equals the number of occupied clusters. In the hard-wall limit, the barriers at empty sites divide the ring into intervals, each with a conserved particle number. Consequently, $M$ cannot decrease in a feedback cycle, and $T_N(\phi)$ has a block triangular form when configurations are ordered by $M$. For $N\leq L/2$, the configurations with $M=N$ form an invariant configuration sector
\begin{equation}
 \mathcal R=\{m:M(m)=N\},\qquad
 T_{\mathcal R}(\phi)=T_N(\phi)|_{\mathcal R}.
 \label{half:invariant-sector}
\end{equation}
$\mathcal R$ consists of configurations with no adjacent particles. Every transition from such a configuration stays in $\mathcal R$, so $T_{\mathcal R}(0)$ is stochastic and describes the dynamics within this sector. The remaining diagonal blocks describe evolution at fixed cluster number, including decay into configurations with more clusters. The block structure and local transition probabilities are derived in Appendix~\ref{app:half-filling}. In $\mathcal R$, the number of excess holes is $L-2N$. We consider rings with zero, one, and two excess holes in turn.

\subsection{Spectral loops at exact half filling}
\begin{figure}[tbp]
 \centering
 \includegraphics[width=0.7\columnwidth]{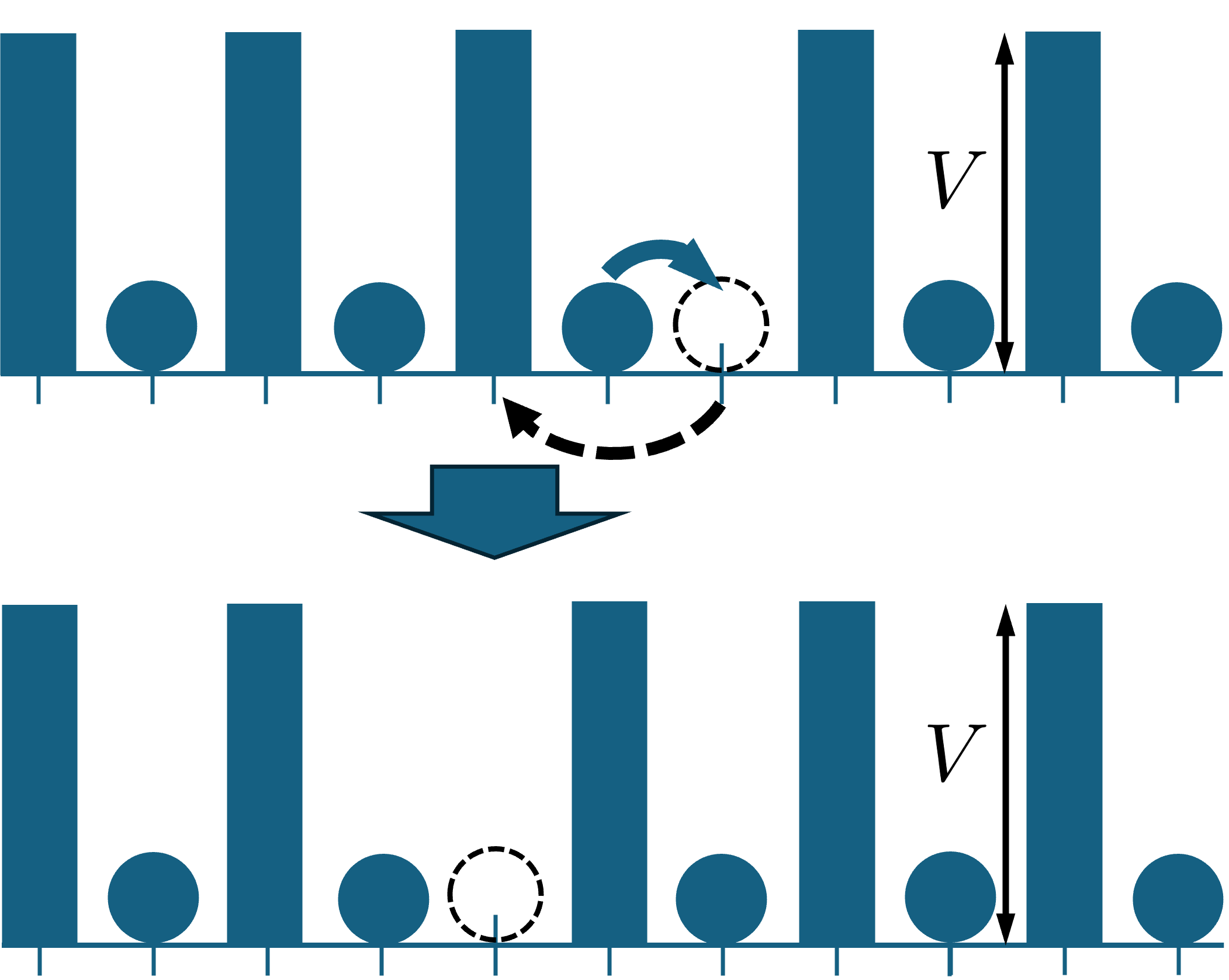}
 \caption{Local motion of a hole defect in the hard-wall limit. Filled circles denote particles, bars denote barriers, and the dashed circle marks the defect. A particle hops one site to the right with probability $p=\sin^2(J\tau)$. After the barrier update (bottom), the $00$ bond has shifted two sites to the left.}
 \label{fig:half-filled-defect-motion}
\end{figure}

At $L=2N$, the invariant sector $\mathcal R$ contains only two configurations, $\ket{1010\cdots10}$ and $\ket{0101\cdots01}$. Every empty site is a barrier, so both configurations are absorbing and $T_{\mathcal R}(\phi)=I_2$. Each configuration in the $M=N-1$ block contains one adjacent particle pair and one hole defect, an empty site without a barrier. Before the defect reaches the pair, a rightward particle hop moves the defect two sites to the left, as shown in Fig.~\ref{fig:half-filled-defect-motion}. When they meet, the pair evolves within a three-site interval and can either advance or split. Splitting takes the configuration into the absorbing sector.

\begin{figure*}[!t]
 \centering
 \includegraphics[width=\textwidth]{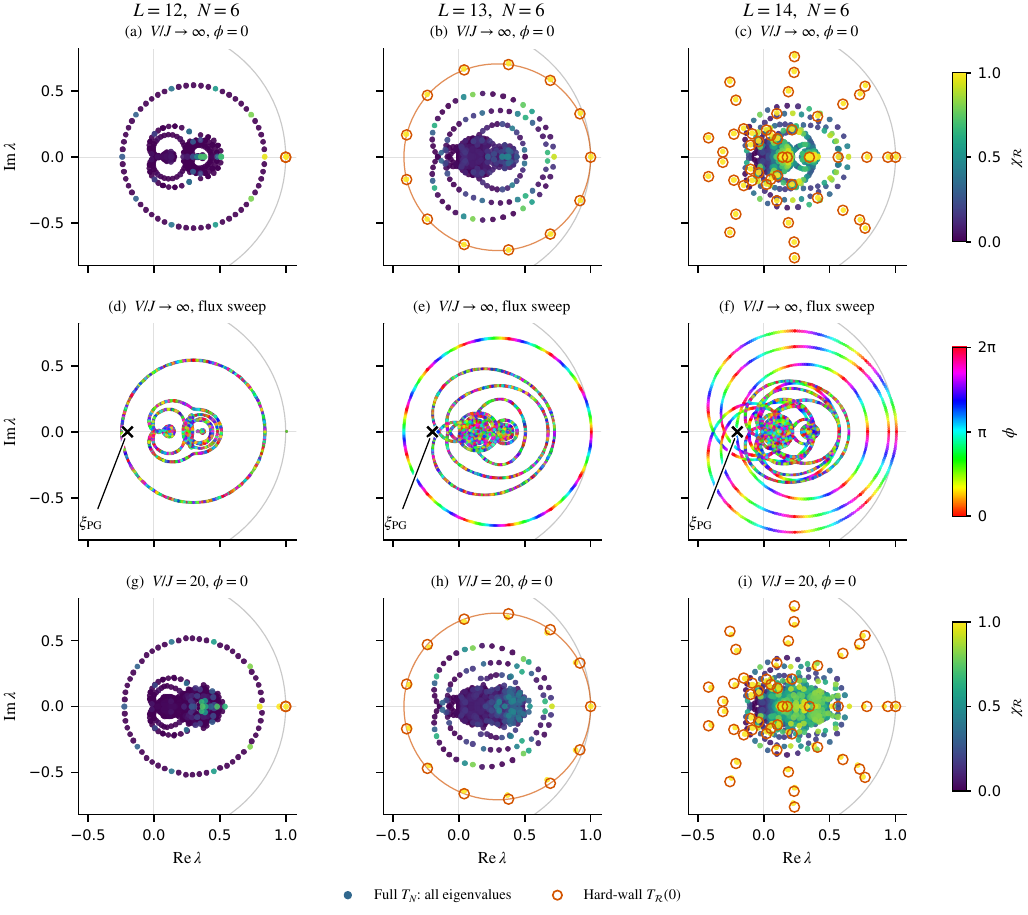}
 \caption{Complete spectra of the configuration matrix $T_N(\phi)$
 near half filling with PBCs and $J\tau=1$.
 The columns correspond to zero, one, and two excess holes at fixed $N=6$.
 Panels (a),(d),(g) show $L=12$, $N=L/2=6$, $D_N=924$.
 Panels (b),(e),(h) show $L=13$, $N=(L-1)/2=6$, $D_N=1716$.
 Panels (c),(f),(i) show $L=14$, $N=L/2-1=6$, $D_N=3003$.
 (a)--(c) Hard-wall ($V/J\to\infty$) spectra of $T_N(0)$.
 (d)--(f) Hard-wall spectra of $T_N(\phi)$ at 33 uniformly spaced fluxes in $[0,2\pi]$, colored by $\phi$.
 With either 128 or 256 flux intervals, the full-channel determinant gives windings of $+6$, $+1$, and $+5$ about the reference point $\xi_{\mathrm{PG}}=-0.2$ (black cross) in (d), (e), and (f), respectively.
 (g)--(i) Finite-barrier spectra of $T_N(0)$ at $V/J=20$.
 In the zero-flux rows, color denotes the right-eigenvector weight on configurations with no adjacent particles $\chi_{\mathcal R}=\|\Pi_{\mathcal R}r\|_2^2/\|r\|_2^2$.
 Orange circles in the zero-flux rows mark the exact hard-wall spectrum of $\mathcal R$ [Eq.~\eqref{half:invariant-sector}].
 The single-defect circles in (b),(h) follow Eq.~\eqref{half:single-defect-spectrum}, and the two-defect eigenvalues in (c),(i) follow Eq.~\eqref{half:two-hole-polynomial}.
 All panels use the same axes, with the gray unit circle as a reference.
 All matrices are constructed and diagonalized in double precision. The hard-wall matrices are strongly nonnormal, but their zero-flux eigenvalues obtained from the full matrix and from its momentum blocks agree within about $10^{-3}$.}
 \label{fig:half-filled-comparison}
\end{figure*}

Figure~\ref{fig:half-filled-comparison}(a) shows the complete zero-flux spectrum at $L=12$, $N=6$, and $J\tau=1$. It has precisely two stationary modes, corresponding to classical mixtures of the absorbing configurations. Under flux insertion, the remaining eigenvalues trace several loops [Fig.~\ref{fig:half-filled-comparison}(d)]. The outer loop belongs to the $M=N-1$ block, where repeated motion before absorption produces a directed cycle of decaying modes. For the same parameters and $\xi_{\mathrm{PG}}=-0.2$, the determinant winding under one-sided flux insertion is $ W_6(-0.2)=6$, which is equal to the particle number.
The directed-cycle description gives the corresponding winding analytically, as derived in Appendix~\ref{app:half-filling}. Its positive sign reflects the rightward motion of the particles before absorption. This example shows that the many-body winding can characterize directional relaxation even when the final stationary configurations are immobile.

\subsection{A stable single-defect loop on odd rings}
An odd ring with $L=2N+1$ has a single excess hole. Its invariant sector contains $D_{\mathcal R}=L$ configurations with only one mobile defect. During a cycle, the particle immediately to the left of the defect stays in place with probability $q=\cos^2(J\tau)$ or hops right with probability $p=\sin^2(J\tau)$. The latter event moves the defect left by two sites, as illustrated in Fig.~\ref{fig:half-filled-defect-motion}. Since $L$ is odd, repeated hops visit all $L$ configurations. Let $S$ denote this cyclic permutation. The configuration matrix under one-sided flux insertion is
\begin{equation}
 T_{\mathcal R}(\phi)=qI+p e^{i\phi/L}S,\qquad S^L=I,
 \label{half:single-defect-matrix}
\end{equation}
where each rightward particle hop acquires a phase factor $e^{i\phi/L}$. Its eigenvalues are
\begin{equation}
 \lambda_n(\phi)=q+p e^{i(\phi+2\pi n)/L},
 \quad n=0,\ldots,L-1.
 \label{half:single-defect-spectrum}
\end{equation}
The spectral flow fills a circle whose center and radius are independent of $L$. The determinant winding is $W_{\mathcal R}(\xi_{\mathrm{PG}})=1$ inside this circle and zero outside. The numerical spectra in Fig. \ref{fig:half-filled-comparison} agree with this description for $L=13$, $N=6$, and $J\tau=1$. Panel (b) shows the eigenvalues at zero flux, while panel (e) shows their motion along the circle as the flux is varied.

Thus, within the invariant sector $\mathcal R$, the mobile defect retains a nontrivial spectral loop and a finite point gap irrespective of the system size. This provides a finite-density realization of quasiparticle topology induced by feedback.
The winding $W_{\mathcal R}=+1$ signals robust transport of the particles to the right, accompanied by the motion of the defect to the left.
Appendix~\ref{app:single-defect} derives the sector point gap and the zero-flux relaxation gap.

\subsection{Two excess holes below half filling}
Removing one particle from an even half-filled ring leaves $N=L/2-1$ particles and $N+2$ empty sites ($L=2N+2$). In the invariant sector $\mathcal R$, the two empty sites without barriers are the defects.

When the two defects lie in different gaps between particles, they form two $00$ bonds, and two particles can move independently. Each particle can induce the single-defect motion shown in Fig.~\ref{fig:half-filled-defect-motion}, shifting the defect two sites to the left, but they cannot pass one another. When the two defects meet, they form a $000$ segment. The particle immediately to its left can then move on a trimer, which determines the transition probabilities of the defects.

The occupations alternate between the two $00$ bonds, so their separation is odd. One bond starts on an even site and the other on an odd site, and the two-site hops preserve this parity. These two positions uniquely determine the configuration, so $D_{\mathcal R}=(L/2)(L/2)=L^2/4$. Each configuration can evolve into at most four final configurations in one cycle. Writing $\ell=L/2$, translation by two sites reduces its spectrum to $\ell$ tridiagonal problems of dimension $\ell$, each describing the relative distance of the two defects. Appendix~\ref{app:two-holes} derives their exact characteristic polynomial, including the contact conditions, and expresses the determinant winding as a count of polynomial roots inside the unit circle. Figure~\ref{fig:half-filled-comparison}(c) compares this exact invariant-sector spectrum with the full configuration spectrum at $L=14$, $N=6$, and $J\tau=1$.

\begin{figure*}[!t]
 \centering
 \includegraphics[width=\textwidth]{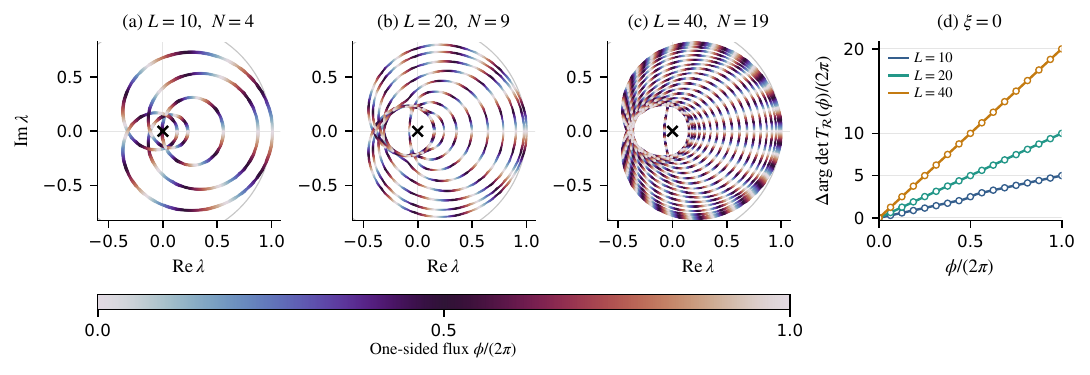}
 \caption{Spectra and winding in the two-excess-hole invariant sector
 in the hard-wall limit, with PBCs, $N=L/2-1$, and $J\tau=1$.
 (a)--(c) Flux spectra of $T_{\mathcal R}(\phi)$ for $L=10,20,40$,
 with dimensions $25,100,400$, respectively. Color denotes the
 one-sided flux $\phi$; the marked reference point is
 $\xi_{\mathrm{PG}}=0$.
 (d) Change of the continuously tracked phase of
 $\det T_{\mathcal R}(\phi)$, divided by $2\pi$.
 Spectra and lines use 128 flux intervals; open circles in (d) show
 selected points from the 64-interval calculation.
 Both grids yield windings $5,10,20$, in agreement with the analytic
 root count [Eq.~\eqref{half:two-hole-winding}], and the sampled point
 gaps remain open. These are sector windings of $T_{\mathcal R}$;
 the full-channel winding at the origin is undefined. The eigenvalues are obtained by double-precision diagonalization of the relative-coordinate blocks. 
 }
 \label{fig:two-hole-flux}
\end{figure*}

Figure~\ref{fig:two-hole-flux}(a)--(c) shows the invariant-sector flux spectra for $L=10,20,40$, which contain several loops associated with the relative motion of the defects. At $J\tau=1$ and $\xi_{\mathrm{PG}}=0$, their windings are respectively $W_{\mathcal R}(0)=5,10,20$ [Fig.~\ref{fig:two-hole-flux}(d)]. They obey $W_{\mathcal R}(0)=L/2$ exactly for every even $L\geq10$ at $J\tau=1$ (see Sec.~\ref{half:phase-transitions} and Appendix~\ref{app:two-holes}). Thus, the winding grows with system size even though the local feedback protocol is unchanged. 

\subsection{Feedback-time-driven topological transitions}
\label{half:phase-transitions}
We next examine topological transitions in the defect sectors as the feedback time is varied. We define a transition as a change in the point-gap winding at the fixed reference point $\xi=0$, accompanied by the closing and reopening of the point gap.
Complete occupation measurement produces exact zero eigenvalues of $\tilde{\mathcal E}_N(\phi)$ at every flux, so we consider the truncated configuration blocks, whose point gaps at the origin can remain open.

At exact half filling, $N=L/2$, the transient $M=N-1$ block undergoes a transition. In this block, the particle immediately to the left of the defect stays in place or hops to the right with the probabilities $q=\cos^2(J\tau)$ and $p=\sin^2(J\tau)$ introduced above. When the defect meets the adjacent pair, the pair stays in place with probability $a=[1+\cos(\sqrt2J\tau)]^2/4$, advances by one site with probability $b=[1-\cos(\sqrt2J\tau)]^2/4$, and splits otherwise. The determinant of this block [Eq.~\eqref{half:transient-determinant}] then gives
\begin{equation}
 W_{M=N-1}(0)=
 \begin{cases}
 N,&p^{N-2}b>q^{N-2}a,\\
 0,&p^{N-2}b<q^{N-2}a.
 \end{cases}
 \label{half:transient-phase-diagram}
\end{equation}

For the single-defect sector at $N=(L-1)/2$, the exact circle gives
\begin{equation}
 W_{\mathcal R}(0)=
 \begin{cases}
 1,&\sin^2(J\tau)>\cos^2(J\tau),\\
 0,&\sin^2(J\tau)<\cos^2(J\tau).
 \end{cases}
 \label{half:single-phase-diagram}
\end{equation}
The transition condition is $p=q=1/2$, giving the critical times $J\tau=\pi/4$ and $3\pi/4$
within $0\leq J\tau\leq\pi$. The nontrivial phase occupies
$\pi/4<J\tau<3\pi/4$.
The sequence repeats with period $\pi$ in $J\tau$ in this sector. At either critical time, the point gap $\delta_{\mathcal R}(0)=|\cos(2J\tau)|$ closes at $\phi=\pi$ for every odd $L$. The relaxation gap remains nonzero at both critical times for every finite $L$.

Finally, for two excess holes ($N=L/2-1$), the point-gap transition times can be determined exactly (see Appendix~\ref{app:two-holes}).
In particular, the invariant-sector winding about the origin is
\begin{equation}
 W_{\mathcal R}(0)=\frac{L}{2}\qquad(J\tau=1,\; L\geq10\ \text{even}).
 \label{half:two-hole-origin-size-law}
\end{equation}
At this feedback time, contact between the holes also supports a relaxation mode at zero flux and momentum. On a large ring, its amplitude is largest when the holes are close together and decays exponentially at larger separations.

The corresponding phase diagrams and transition points for finite rings are presented in Appendix~\ref{app:half-phase-transitions}.

\subsection{Spectra at fixed defect number}
\label{half:fixed-defect-comparison}
\begin{figure*}[t]
 \centering
 \includegraphics[page=2,trim=0 0 0 50bp,clip,width=0.96\textwidth]{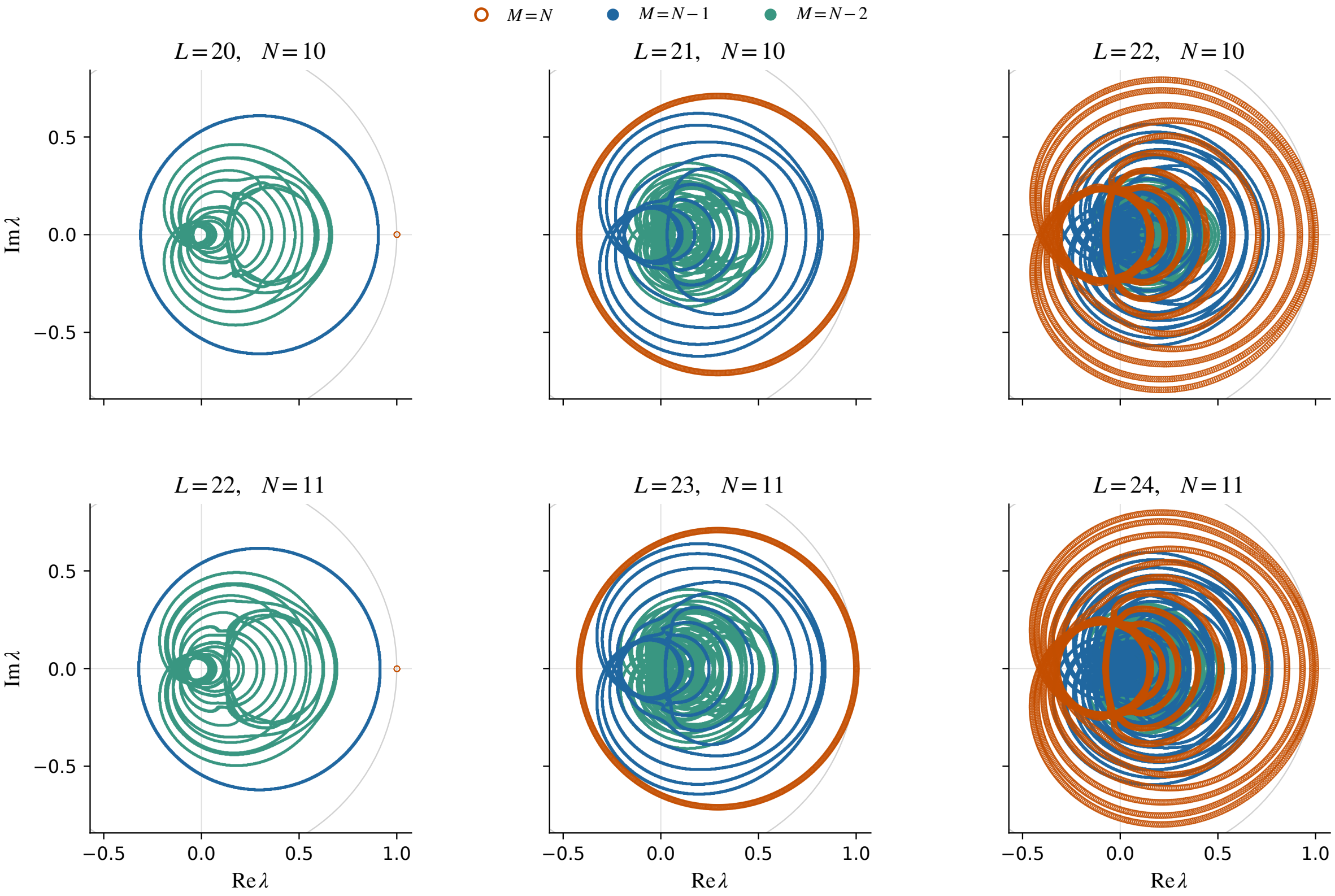}
 \caption{Spectra of the $M=N,N-1,N-2$ blocks on periodic rings in the hard-wall limit at $J\tau=1$, sampled at 33 equally spaced fluxes in $[0,2\pi]$. In that order (orange, blue, green), the defect counts are $(0,1,2)$ in the left column ($L=2N$), $(1,2,3)$ in the middle ($L=2N+1$), and $(2,3,4)$ in the right ($L=2N+2$). From left to right, the top row shows $L=20,21,22$ at $N=10$, and the bottom row shows $L=22,23,24$ at $N=11$.
 The gray circle marks $|\lambda|=1$.
 The eigenvalues are obtained by double-precision diagonalization of the momentum blocks. 
 }
 \label{fig:half-defect-sectors}
\end{figure*}

Of the $L-N$ empty sites, $M$ are barriers. The remaining $h=L-N-M$ empty sites form mobile hole defects. In Fig.~\ref{fig:half-defect-sectors}, the blue loop at exact half filling (left) and the orange loop on the odd rings (middle) both correspond to $h=1$.

For $h=2$, the green (left), blue (middle), and orange (right) spectra form similar families of loops with different radii and spacings. 
At fixed $h$ and $N-M$, the density approaches half filling as $L$ increases. The observed similarities therefore suggest that sectors with the same number of defects have similar spectral structures in the limit $L\to\infty$ at fixed $h$.
All three two-hole blocks have the same scattering dispersion for two independent defects and obey the same trimer contact rule when the defects meet in an alternating region. These common features explain the similar shapes of their bulk spectra. Whether their complete limiting eigenvalue sets coincide remains open.
Appendix~\ref{app:fixed-defect-comparison} gives the bulk limit and the sector winding at fixed $h$.

As shown by Eqs.~\eqref{half:transient-phase-diagram} and \eqref{half:two-hole-origin-size-law}, the winding number itself can diverge even if the point gap remains open in the limit $L\to\infty$. Nevertheless, as one can infer from the scalings of Eqs.~\eqref{half:transient-phase-diagram} and \eqref{half:two-hole-origin-size-law}, it can still be meaningful under a proper normalization. In fact, if we define the normalized winding $W'_M = \frac{LW_M(0)}{D_M}$, where $D_M$ is the dimension of the sector, it equals the defect number $h$ at $J\tau=1$ in the limit $L\to\infty$ (see Appendix~\ref{app:fixed-defect-comparison}).
A suitably normalized winding may therefore remain a meaningful characteristic of the collective dynamics even when the winding itself diverges. 

\subsection{Finite barriers}
For finite $V$, particles can cross the barrier sites, so the block structure at fixed cluster number is no longer exact. Panels (g)–(i) in the bottom row of Fig. 7 show the zero-flux spectra at $V/J=20$ and $J\tau=1$, below the hard-wall results for the same sizes and fillings. 

At exact half filling, leakage changes the stationary dynamics; finite barriers allow particles to leave the alternating configurations during a feedback cycle. Their stationary degeneracy is lifted and only one stationary mode remains, while the transient spectral loops are still visible [Fig.~\ref{fig:half-filled-comparison}(g)].

The outer single-defect loop remains visible, although slightly displaced from the hard-wall circle [Fig.~\ref{fig:half-filled-comparison}(h)]. Its right eigenvectors remain strongly concentrated on the configurations in $\mathcal R$, as quantified by the squared projection weight $\chi_{\mathcal R}=\sum_{m\in\mathcal R}|r_m|^2/\sum_m|r_m|^2$. For two excess holes, Fig.~\ref{fig:half-filled-comparison}(i) also shows several branches near the hard-wall reference spectrum. These observations support the association of the loops with moving defects despite leakage into other configurations, consistent with a quasiparticle interpretation. The projection weights help identify the physical character of the modes, but determining their topology requires tracking an invariant spectral subspace throughout the flux cycle.

\subsection{Skin accumulation near half filling}
\label{half:nhse}
To examine the boundary response, we reconstruct the feedback operations on an open chain with sites $0,\ldots,L-1$. The hopping sum in Eq.~\eqref{half:rule} then ends at $L-2$, and the barrier rule is $b_j=(1-m_j)m_{j+1}$ for $j<L-1$, with $b_{L-1}=0$. These measurement and conditional unitary operations define a CPTP channel under OBCs. The boundary modification acts on the microscopic protocol, as required for feedback channels \cite{Nakagawa2025}.
\begin{figure*}[!t]
 \centering
 \includegraphics[width=\textwidth]{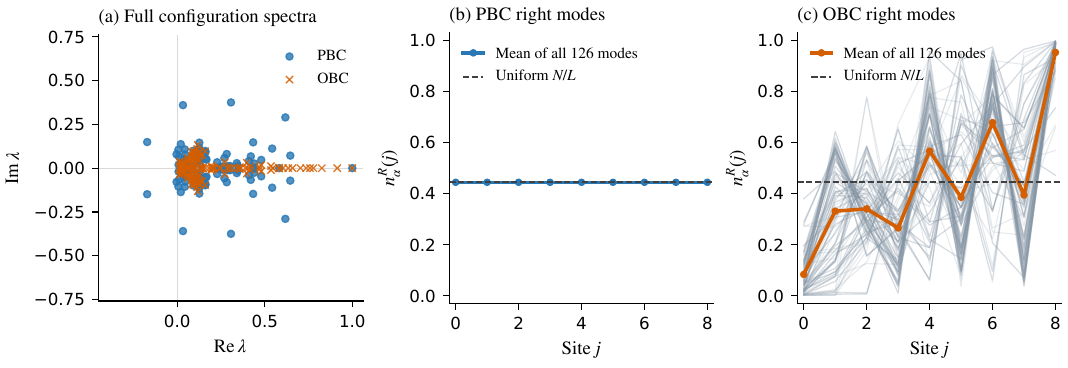}
 \caption{Boundary sensitivity of the configuration matrix $T_N$
 near half filling at $L=9$, $N=4$,
 $V/J=4$, and $J\tau=1$.
 (a) All 126 eigenvalues under PBCs and OBCs at zero flux.
 (b),(c) Right-mode site profiles defined by Eq.~\eqref{half:skin-profile}.
 Thin lines show all 126 modes, thick lines their arithmetic mean,
 and dashed lines the uniform value $N/L$.
 Each profile sums to $N$; the OBC profiles shift toward the right end.
 Both boundary conditions are implemented in the measurement and conditional Hamiltonians, retaining complete positivity and trace preservation property.
 Both matrices are constructed and diagonalized in double precision. This is sufficient at the present size and barrier height, where the eigenvalue condition numbers \cite{Wilkinson1965,Trefethen2005} are at most $1.7\times10^5$ under OBCs. 
 }
 \label{fig:half-filled-skin}
\end{figure*}

The hard-wall limit gives an exact explanation of the spectral sensitivity. The open-chain configurations without adjacent particles form an invariant sector $\mathcal R_{\mathrm O}$. For occupied positions $x_1<\cdots<x_N$, particle $i<N$ evolves in the interval $[x_i,x_{i+1}-2]$, and the last particle evolves in $[x_N,L-1]$. Every particle starts at the left endpoint of its interval and therefore has non-negative displacement after each measurement. Ordering configurations by $\sum_i x_i$ makes $T_{\mathcal R_{\mathrm O}}$ triangular, so its eigenvalues are the non-negative stay probabilities. In particular, the complex periodic spectral loops disappear.

We investigate the $L=2N+1$ case for simplicity. Opening the chain changes the dimension of this sector from $L$ to $\binom{N+2}{2}$; the periodic single-defect matrix cannot simply be truncated to an $L$-state open shift. 
Under OBC, two defects can exist in $\mathcal{R}_O$ when a particle is at the left end. For configurations with one defect, the stay probabilities are $1$ for those whose defect is at the left end, and $q = \cos^2(J\tau)$ for others. For two-defect configurations, the stay probabilities are $a = \frac{[1 + \cos(\sqrt{2}J\tau)]^2}{4}$ if the defects are adjacent, and $q^2$ if they are separated.
Therefore, the exact characteristic polynomial is
\begin{align}
 & \det[T_{\mathcal R_{\mathrm O}}-\lambda I]\notag\\
 = & (1-\lambda)(q-\lambda)^N(a-\lambda)^N(q^2-\lambda)^{N(N-1)/2},
 \label{half:open-sector-spectrum}
\end{align}
where the multiplicities count the number of configurations. Within this sector and for generic feedback times, the unique absorbing configuration is the rightmost alternating configuration $x_i=2i$.

Finite barriers permit backward motion and give a direct numerical test away from this $V\to\infty$ limit. Figure~\ref{fig:half-filled-skin} compares the complete configuration spectra and right-mode profiles at $L=9$, $N=4$, $V/J=4$, and $J\tau=1$. The periodic complex spectrum is strongly compressed toward the real axis under OBCs. The site profiles defined by
\begin{equation}
 n_\alpha^R(j)=
 \frac{\sum_{m:j\in m}|r_\alpha(m)|^2}{\sum_m|r_\alpha(m)|^2},
 \qquad \sum_jn_\alpha^R(j)=N,
 \label{half:skin-profile}
\end{equation}
are uniform under PBCs, whereas the open-chain modes accumulate toward the right. All 126 open-chain modes have particle center $N^{-1}\sum_jj n_\alpha^R(j)>4$, with mean $5.12$, compared with the periodic value $4$. 
Together with the boundary-sensitive spectrum, they provide finite-size evidence for the NHSE near half filling. We note that the localization is not exponential because, at finite density, exclusion prevents all particles from occupying a fixed number of boundary sites.

\section{Conclusions and Discussion}
\label{sec:conclusion}
In this work, we have formulated the point-gap topology of quantum many-body feedback control with strong $U(1)$ symmetry. 
Flux insertion into one factor of the doubled Hilbert space, specified at the level of the feedback protocol, defines a many-body spectral winding and connects it to the conventional single-particle Bloch winding. Applying this framework to many-body chiral Maxwell's demons, we have shown that measurement-conditioned feedback generates collective dynamics even when the conditional Hamiltonians contain no explicit interaction terms. In the two-particle models, collective pair motion produces spectral loops with nontrivial winding. At and near half filling, the topology characterizes the directed motion and relaxation of defects in a dense background. In particular, the hard-wall single-defect sector on an odd ring has an exact spectral circle and winding independent of system size, whereas its relaxation gap closes as the system grows. This shows that a stable sector topology can coexist with slow relaxation at finite density. Our analysis also distinguishes the topology of selected collective modes from that of the complete many-body spectrum: a collective loop can retain a well-defined winding even when the full spectrum does not possess the corresponding point gap, while the winding of a larger sector can grow with system size. Even in the latter case, a suitably normalized winding may remain meaningful in the thermodynamic limit. In both models, the sign of the winding reflects the direction of the transport. These results identify feedback-induced collective degrees of freedom as a useful basis for characterizing transport and relaxation in quantum many-body feedback control from a topological perspective.

The many-body chiral Maxwell's demons studied here are of potential experimental relevance.
They require only occupation measurements and potential barriers conditioned on the measurement outcomes, which are compatible with the site-resolved measurement and local control techniques developed for ultracold atoms~\cite{Bakr2009Nature,Sherson2010Nature,PhysRevLett.133.063401,Endres2016Science}.
The collective transport and relaxation of pairs and defects discussed in this work may therefore be experimentally accessible.
Realizing a feedback protocol, however, does not amount to realizing the flux insertion that defines its topological invariant.
In our formalism, the flux is inserted only into the ket space, so that the resulting map is generally not CPTP and cannot be implemented as a physical operation.
Nevertheless, for the models studied here, the winding number can in principle be reconstructed from the transition probabilities between configurations.
Whether the winding number is similarly related to observable quantities for general feedback protocols remains an open problem.

Another issue is the bulk--boundary correspondence: although our models exhibit boundary accumulation of eigenmodes, a general relation between point-gap topology and the NHSE remains to be established, both for quantum feedback channels and for non-Hermitian many-body systems.

Finally, an important direction for future work is to connect the present framework to information thermodynamics.
This requires, first, understanding the point-gap topology of many-body feedback control in the thermodynamic limit at general fillings, since our finite-density analysis is restricted to sectors with a fixed number of hole defects near half filling.
Second, topological collective dynamics must be related to information acquisition, entropy production, and the energetic cost of measurement and feedback.
Establishing these relations would help assess how the stability of collective transport is reflected in the thermodynamic resources required for many-body control.

\section*{Acknowledgments}
This work was supported by JST ERATO Grant Number JPMJER2302, Japan. 
J.W. is supported by the World-leading Innovative Graduate Study Program for Materials Research, Information, and Technology (MERIT-WINGS) of the University of Tokyo. T.S. is supported by JST CREST Grant No. JPMJCR20C1 and by the Institute of AI and Beyond of the University of Tokyo. Z.G. acknowledges support from the University of Tokyo Excellent Young Researcher Program.

\section*{AI Use Disclosure}
The authors used ChatGPT (OpenAI, GPT-6.2 Astra and GPT-6.3 Astra) to assist with the organization and writing of the manuscript, mathematical derivations, and the development of numerical computation codes. The authors directed the use of the AI tool, independently verified the mathematical derivations, and reviewed and tested the generated code. The authors take full responsibility for the content and results presented in this work.

\section*{Data avialability}
The source code to reproduce the numerical data and figures in this work is openly available on GitHub and archived on Zenodo \cite{wen_junxuan_2026_25443174}.

\bibliography{Manuscript}

\appendix

\section{Protocol dependence of the one-sided flux winding}
\label{app:protocol-flux}

Consider two protocols that measure the position of a single particle on a ring of $L$ sites, with projectors $P_j=\ket{j}\bra{j}$. The first ends with the measurement. In the second, outcome $j$ triggers $L$ nearest-neighbor swaps that carry the particle from $j$ once around the ring to the right and back to $j$. At zero flux each swap has unit transfer amplitude, so both protocols have identical Kraus operators $K_j=P_j$ and give the same dephasing channel.

In the uniform gauge, $P_j$ is unchanged and each rightward transfer acquires a phase $e^{i\phi/L}$ by Eq.~\eqref{eq:local-peierls}. Thus
\begin{equation}
 K_j^{\rm meas}(\phi)=P_j,\qquad
 K_j^{\rm lap}(\phi)=e^{i\phi}P_j .
\end{equation}
The phase cancels in the physical channel but survives in the one-sided matrix of Eq.~\eqref{eq:one-sided-flux}. Both one-sided matrices annihilate the off-diagonal operators $\ket{j}\bra{k}$ for $j\ne k$. Each of the $L$ diagonal operators $P_j$ has eigenvalue $1$ for measurement alone and $e^{i\phi}$ after one lap. Hence for any reference point $0<|\xi|<1$,
\begin{equation}
 W_1^{\rm meas}(\xi)=0,\qquad W_1^{\rm lap}(\xi)=L .
\end{equation}

In this example, the particle travels around the entire ring, so that the number of swaps per cycle grows with $L$. At finite density, the protocol dependence persists even when every operation is local and the number of operation layers is independent of $L$. Consider $N\geq2$ particles on the ring and a measurement of all site occupations. For an outcome $m$ with occupied sites $x_1<\cdots<x_N$, set $x_{N+1}=x_1+L$ and define the spacings $q_i=x_{i+1}-x_i$. We fix an integer $r\geq2$ independent of $L$ and denote by $\mathcal C_r$ the set of outcomes with $2\leq q_i\leq r$ for all $i$. The first protocol again ends with the measurement. In the second, if $m\in\mathcal C_r$, every particle is moved to the right to the position of its right neighbor, and otherwise nothing is done. This motion consists of $r$ layers of nearest-neighbor swaps. In layer $n=1,\ldots,r$, each particle with $q_i\geq n$ hops from $x_i+n-1$ to $x_i+n$. Because all spacings are at least two, the swaps within a layer act on disjoint links and the target sites are empty. Each swap can be generated by the hopping term $J(c_{j+1}^\dagger c_j+\mathrm{H.c.})$ acting for a time $\pi/(2J)$, so that the protocol satisfies the locality assumption of Sec.~\ref{sec:invariant}. Only the decision whether to move the particles uses the entire measurement record.

After the last layer, the same sites as in $m$ are occupied. Each particle has moved by at most $r$ sites, but the spacings add up to $\sum_iq_i=L$, and the total displacement is therefore $L$. The Kraus operators are
\begin{equation}
 K_m^{\rm meas}(\phi)=P_m,\qquad
 K_m^{\rm shift}(\phi)=
 \begin{cases}
 \eta_m e^{i\phi}P_m,&m\in\mathcal C_r,\\
 P_m,&m\notin\mathcal C_r,
 \end{cases}
\end{equation}
where $P_m=\ket{m}\bra{m}$ and $\eta_m$ is a flux-independent phase that includes the fermionic exchange sign. Since $\eta_m$ cancels in $K_m\otimes K_m^*$, both protocols give the same dephasing channel at zero flux. Their windings for $0<|\xi|<1$ are nevertheless
\begin{equation}
 W_N^{\rm meas}(\xi)=0,\qquad W_N^{\rm shift}(\xi)=|\mathcal C_r|,
\end{equation}
where $|\mathcal C_r|$ is the number of outcomes in $\mathcal C_r$, which is nonzero for $1/r\leq N/L\leq1/2$. At half filling, $r=2$ is sufficient. The set $\mathcal C_2$ then consists of the two alternating configurations, and two layers of swaps give $W_N^{\rm shift}(\xi)=2$ for every $L=2N$. The protocol dependence is thus not an artifact of operations whose depth grows with the system size.

Earlier work applied one-sided flux insertions to continuous-time Lindbladians~\cite{Yoshida2020Liouvillian} and used them to define a spectral winding number~\cite{Hamanaka2023Liouvillian,Sambhare2026}.
In those models the local Hamiltonian and jump terms specify which links each elementary process crosses. Inserting flux in the generator assigns a phase to each transfer amplitude before the transfers are composed into paths. A zero-flux Kraus operator for a complete discrete-time cycle already sums the path amplitudes for a given measurement record. It can therefore lose the information needed to assign those phases, as the examples above illustrate.

\section{Configuration-space reduction}
\label{app:configuration-reduction}
Let $\ket{u_m(\phi)}=U_m(\phi)\ket{m}$, so that
$K_m(\phi)=\ket{u_m(\phi)}\bra{m}$ for the occupation measurement protocol.
Define the rectangular matrices
\begin{align}
 A_\phi&=\sum_m
 \bigl[\ket{u_m(\phi)}\otimes\ket{u_m(0)}^*\bigr]\bra{m},\\
 B&=\sum_m \ket{m}\bigl[\bra{m}\otimes\bra{m}^*\bigr].
\end{align}
Then $\tilde{\mathcal E}_N(\phi)=A_\phi B$, whereas $T_N(\phi)=BA_\phi$ acts on the $D_N$ occupation configurations.
Sylvester's determinant identity gives
\begin{equation}
 \det[\tilde{\mathcal E}_N(\phi)-\xi I]
 =(-\xi)^{D_N^2-D_N}\det[T_N(\phi)-\xi I].
 \label{eq:configuration-determinant}
\end{equation}
Thus the reduced matrix gives every nonzero channel eigenvalue, including its algebraic multiplicity, and exactly the same winding for $\xi\ne0$.
The full channel has at least $D_N^2-D_N$ zero eigenvalues, so a winding of $\det T_N(\phi)$ at $\xi=0$ is a reduced-sector invariant.

If $T_N(\phi)\ket{v}=\lambda \ket{v}$ with $\lambda\ne0$, then $A_\phi \ket{v}$ is an eigenvector of the Liouville matrix.
At zero flux, the diagonal component of the channel eigenoperator $R$ whose Liouville representation is $\tilde{R} = A_0v$ satisfies
\begin{align}
    \bra{m}R\ket{m} & = \left[ \bra{m} \otimes \bra{m}^* \right] \tilde{R}\notag\\
    & = \left[ \bra{m} \otimes \bra{m}^* \right] A_0 \ket{v}\notag\\
    & = \bra{m} BA_0 \ket{v}\notag\\
    & = \lambda \braket{m}{v}
\end{align}
The configuration weights of the right eigenvectors used in this paper therefore measure localization of the diagonal elements of $R$. We note that they are not occupation probabilities of a positive density matrix.

Similarly, if $\sum_n l(n)[T_N(\phi)]_{nm}=\lambda\,l(m)$, then $\sum_m l(m)\bigl[\bra{m}\otimes\bra{m}^*\bigr]$ is a left eigenvector of the Liouville matrix with the same eigenvalue. It represents the operator $O=\sum_m l(m)\ket{m}\bra{m}$, which is diagonal in the occupation basis. At zero flux, $\sum_m K_m^\dagger OK_m=\lambda O$ with $K_m=K_m(0)$, so that the expectation value of $O$ is multiplied by $\lambda$ in each feedback cycle.

The quadratic conditional Hamiltonians also reduce the propagation to a one-particle calculation. If $h_m(\phi)$ is the one-particle Hamiltonian and the occupied sites in $m$ and $a$ are $x_1<\cdots<x_N$ and $y_1<\cdots<y_N$, respectively, then
\begin{equation}
 \bra{a}U_m(\phi)\ket{m}
 =\det\left[\left(e^{-i\tau h_m(\phi)}\right)_{y_r x_t}\right]_{r,t=1}^N.
 \label{eq:slater-propagator}
\end{equation}
This expression includes fermionic exchange signs across the periodic boundary and was used to construct the finite-barrier configuration matrices.

In the hard-wall limit, the flux dependence of $T_N(\phi)$ takes a simple form. The barriers confine every particle to a segment of the ring, so that no particle can move around the ring, and a uniform hopping phase $e^{i\phi/L}$ can be gauged away on each segment. A transition from $m$ to $n$ then carries a definite total rightward displacement $d_{nm}$ of the particles, and $\bra{n}U_m(\phi)\ket{m}=e^{i\phi d_{nm}/L}\bra{n}U_m(0)\ket{m}$. Therefore,
\begin{equation}
 [T_N(\phi)]_{nm}=e^{i\phi d_{nm}/L}\,[T_N]_{nm},
 \label{eq:counting-field}
\end{equation}
where $[T_N]_{nm}=|\bra{n}U_m(0)\ket{m}|^2$ is the transition probability between the measured configurations. The one-sided flux thus acts as a counting field for the total displacement: $\sum_n[T_N(\phi)^t]_{nm}$ is the characteristic function $\langle e^{i\phi X_t/L}\rangle$ of the total displacement $X_t$ accumulated over $t$ cycles starting from the configuration $m$. The transition probabilities can be estimated from the record of measurement outcomes of the physical protocol, and $d_{nm}$ is fixed by the two configurations. Hence $T_N(\phi)$, and with it the spectrum and the winding number, can in principle be reconstructed without implementing the flux. For finite barriers, paths that wind around the ring with different displacements interfere, and Eq.~\eqref{eq:counting-field} holds only up to corrections that vanish as $V/J\to\infty$.

In the hard-wall limit, Eq.~\eqref{eq:counting-field} also fixes the sign of the winding. Particles move only to the right, with two exceptions in the two-particle model. For $s=2$, the contraction $q=2\to1$ is compensated by the subsequent departure from $q=1$. For $s=0$, the rear particle of an adjacent pair can hop one site to the left [the $\ell=-1$ process in Eq.~\eqref{n2:adjacent-kernel}], but the particles cannot become adjacent again afterward, so that this transition belongs to no closed sequence of transitions. Every closed sequence of transitions thus has a total displacement equal to a non-negative multiple of $L$. Hence $\det[T_N(\phi)-\xi I]$ is a polynomial in $e^{i\phi}$, and the argument principle gives $W_N(\xi)\geq0$ whenever the point gap at $\xi$ is open.

\section{Two-particle transition kernels and pair winding}
\label{app:n2-kernels}

The relative-coordinate matrix $X_s(k)$ in Eq.~\eqref{n2:bloch} is obtained from the finite-ring blocks in Eq.~\eqref{n2:finite-blocks} by setting $\phi=0$, taking the hard-wall limit $V/J\to\infty$, and then letting $L\to\infty$:
\begin{equation}
 [X_s(k)]_{q'q}
 =\lim_{\substack{L\to\infty\\k_n\to k}}
 \lim_{V/J\to\infty}[X_{s,L}(k_n,0)]_{q'q}.
 \label{n2:bloch-limit}
\end{equation}
Its entries are the Fourier transforms of the zero-flux transition probabilities $p^{(\ell)}_{q'\leftarrow q}$ for impenetrable barriers on the infinite lattice. Here we summarize these kernels, which are used in Sec.~\ref{sec:two-particle}. We choose the left barrier as site zero. The one-particle propagators on the semi-infinite lattice and on an open chain of $M$ sites are
\begin{align}
 g^+_{y,x}(\tau)&=\frac{2}{\pi}\int_0^\pi dp\,
 \sin(py)\sin(px)e^{-2iJ\tau\cos p},\notag\\
 g^{[M]}_{yx}(\tau)&=\frac{2}{M+1}\sum_{r=1}^M
 \sin\frac{\pi ry}{M+1}\sin\frac{\pi rx}{M+1}
 \notag\\[-1mm]
 &\hspace{14mm}\times e^{-2iJ\tau\cos[\pi r/(M+1)]}.
 \label{n2:propagators}
\end{align}
For an initial separation $q\leq s$, the particles start at $1$ and $q+1$ on the same semi-infinite lattice. Antisymmetrization gives
\begin{equation}
 p^{(\ell)}_{q'\leftarrow q}
 =\left|\det\begin{pmatrix}
 g^+_{\ell+1,1}&g^+_{\ell+1,q+1}\\
 g^+_{\ell+q'+1,1}&g^+_{\ell+q'+1,q+1}
 \end{pmatrix}\right|^2,\quad \ell\geq0.
 \label{n2:close-kernel}
\end{equation}
For $q>s$ and $q\geq2$, the two barriers separate the particles into an open chain of length $q-1$ and a semi-infinite lattice. Thus
\begin{equation}
 p^{(\ell)}_{q'\leftarrow q}
 =|g^{[q-1]}_{\ell+1,1}|^2
  |g^+_{q'-q+\ell+1,1}|^2,
 \label{n2:scattering-kernel}
\end{equation}
with $0\leq\ell\leq q-2$ and $q'-q+\ell\geq0$. Summing over all final configurations gives one in either case.

For $s=0,q=1$, one particle initially occupies a barrier, and projecting out all barrier sites would remove the initial state. Instead, the leading evolution preserves barrier occupation. The particle on the barrier moves on a two-site barrier segment, while the other moves on a semi-infinite lattice. The nonzero probabilities are
\begin{align}
 p^{(0)}_{q'\leftarrow1}&=\cos^2(J\tau)|g^+_{q',1}|^2,\quad q'\geq1,\notag\\
 p^{(-1)}_{q'\leftarrow1}&=\sin^2(J\tau)|g^+_{q'-1,1}|^2,\quad q'\geq2.
 \label{n2:adjacent-kernel}
\end{align}
Only the first process returns to $q'=1$. Since Eq.~\eqref{n2:scattering-kernel} cannot reach $q'=1$, the adjacent-pair component is multiplied each cycle by the constant $a_0=\cos^2(J\tau)|g^+_{1,1}|^2$.

We use the decomposition in Eq.~\eqref{n2:block}, with the close-pair region $q\leq\max(1,s)$. Equation~\eqref{n2:scattering-kernel} implies $B_1=0$, so the adjacent-pair component evolves solely under $A_1=a_1$, as used in the main text.

For $s=2$, the process $q=3\to q'=2$ has rear-particle displacement $\ell=1$ and front-particle displacement zero. Equation~\eqref{n2:scattering-kernel} therefore gives the return matrix element
\begin{equation}
 [B_2(k)]_{2,3}=e^{-ik}\sin^2(J\tau)|g^+_{1,1}|^2,
 \label{n2:return-element}
\end{equation}
which is nonzero at generic feedback times. Here the indices denote the physical relative coordinates. To obtain the resulting spectral correction, write an eigenvector as $(r_{\mathrm{pair}},r_{\mathrm{sc}})^T$. Its two block equations are
\begin{align}
 A_2r_{\mathrm{pair}}+B_2r_{\mathrm{sc}}&=z r_{\mathrm{pair}},\notag\\
 C_2r_{\mathrm{pair}}+D_2r_{\mathrm{sc}}&=z r_{\mathrm{sc}}.
\end{align}
For $z\notin\operatorname{spec}D_2$, the second equation yields $r_{\mathrm{sc}}=(zI-D_2)^{-1}C_2r_{\mathrm{pair}}$. Substitution into the first gives
\begin{equation}
 \left[A_2+B_2(zI-D_2)^{-1}C_2\right]r_{\mathrm{pair}}
 =z r_{\mathrm{pair}},
 \label{n2:self-energy}
\end{equation}
which proves Eq.~\eqref{n2:pair-effective}. The spectra discussed in the main text retain this return correction through the full relative-coordinate matrix.

Far from the collision region, the scattering dispersion is
\begin{equation}
 \lambda_{\mathrm{sc}}(k,p)=f(k-p)f(p),\qquad
 f(p)=\sum_{a\geq0}|g^+_{a+1,1}|^2 e^{-ipa}.
 \label{n2:scattering-dispersion}
\end{equation}
At $k=0$ it becomes $|f(p)|^2$, with $|f(0)|^2=1$ by normalization. For the evolution time and reference point considered, one finds
\begin{equation}
 |f(\pi)|^2<\xi_+<a_1(0)<1.
\end{equation}
Continuity therefore places both $\xi_+$ and $a_1(0)$ in the scattering continuum. 

\subsection{Short-distance weights of the eigenmodes}
\label{app:n2-weights}

Here we quantify how the eigenmodes in Fig.~\ref{fig:n2-finite-spectra} are distributed over the particle distance. For fixed $s$ and $\phi$, let $r_\alpha$ and $l_\alpha$ be the right and left eigenvectors of $T_2(\phi)$ with eigenvalue $\lambda_\alpha$, where $\alpha$ labels the eigenmode. Their components are indexed by the two-particle occupation configuration $m$ and satisfy
\begin{align}
 \sum_m[T_2(\phi)]_{nm}r_\alpha(m)
 &=\lambda_\alpha r_\alpha(n),\notag\\
 \sum_n l_\alpha(n)[T_2(\phi)]_{nm}
 &=\lambda_\alpha l_\alpha(m).
\end{align}
If the occupied sites in $m$ are $0\leq x_m<y_m\leq L-1$, define $d(m)=\min\{y_m-x_m,\,L-(y_m-x_m)\}$. Thus $d(m)$ is the particle spacing along the shorter arc of the ring; it equals $q$ in the coordinates $m=(R,q)$. We define the short-distance weight of the right eigenvector as
\begin{equation}
 \chi_\alpha^{\mathrm{R}}=
 \frac{\sum_{m:\,d(m)\leq d_s}|r_\alpha(m)|^2}
      {\sum_m|r_\alpha(m)|^2},
 \label{n2:pair-weight}
\end{equation}
where $d_s=\max(1,s)$ and the sum in the denominator runs over all two-particle configurations. The weight $\chi_\alpha^{\mathrm{L}}$ of the left eigenvector is defined by the same expression with $r_\alpha$ replaced by $l_\alpha$.
For nonzero eigenvalues, $r_\alpha(m)$ is proportional to the configuration-diagonal component of the corresponding right eigenoperator of $\tilde{\mathcal{E}}_2(\phi)$, whereas $l_\alpha(m)$ gives the corresponding left eigenoperator, which is diagonal in the occupation basis (see Appendix~\ref{app:configuration-reduction}). At zero flux, the latter is an observable whose expectation value is multiplied by $\lambda_\alpha$ in each feedback cycle. Thus $\chi_\alpha^{\mathrm{R}}$ measures the localization of a decaying mode in configuration space, and $\chi_\alpha^{\mathrm{L}}$ that of the observable whose expectation value decays with the same eigenvalue.

\begin{figure*}[!t]
 \centering
 \includegraphics[width=\textwidth]{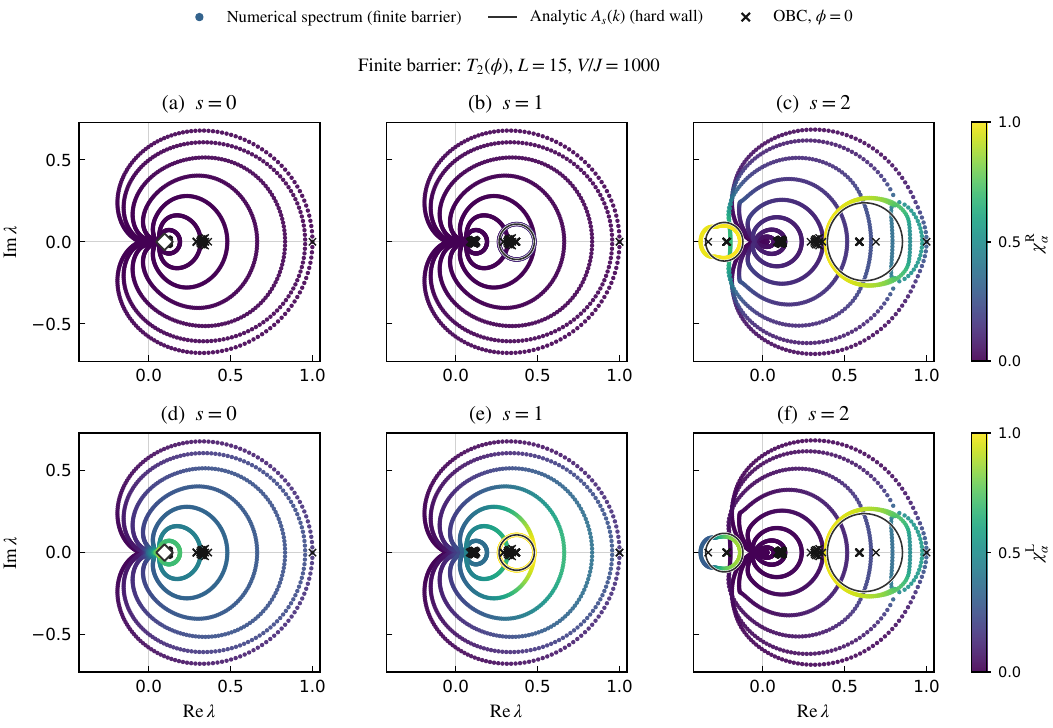}
 \caption{Short-distance weights of the eigenmodes of $T_2(\phi)$ for the spectra in Fig.~\ref{fig:n2-finite-spectra} ($L=15$, $V/J=1000$, $J\tau=1$, and 21 uniformly spaced fluxes $\phi\in[0,2\pi)$).
 Columns correspond to $s=0,1,2$, respectively.
 (a)--(c) Color denotes the weight $\chi_\alpha^{\mathrm{R}}$ of the right eigenvectors in Eq.~\eqref{n2:pair-weight}, which stays below $0.15$ in (a) and (b).
 (d)--(f) Color denotes the weight $\chi_\alpha^{\mathrm{L}}$ of the left eigenvectors.
 Black crosses, the dark-gray diamond, and thin solid curves are the same as in Fig.~\ref{fig:n2-finite-spectra}.
 The eigenvectors are computed in double precision. The full matrix and its momentum blocks give the same $\chi_\alpha^{\mathrm{L}}$ within $10^{-13}$.}
 \label{fig:n2-weights}
\end{figure*}

Figure~\ref{fig:n2-weights} shows the two weights for the spectra in Fig.~\ref{fig:n2-finite-spectra}. For $s=2$, the modes on the two pair loops have large $\chi_\alpha^{\mathrm{R}}$ [Fig.~\ref{fig:n2-weights}(c)]. On the loop with negative real part, $0.96<\chi_\alpha^{\mathrm{R}}<1$ for all $15$ modes at every flux, so that these decaying modes are localized at short distances. Their left weight is smaller and varies along the loop, $0.28<\chi_\alpha^{\mathrm{L}}<0.87$ [Fig.~\ref{fig:n2-weights}(f)]. For $s=0$ and $1$, in contrast, $\chi_\alpha^{\mathrm{R}}<0.15$ for all modes [Figs.~\ref{fig:n2-weights}(a) and \ref{fig:n2-weights}(b)], whereas $\chi_\alpha^{\mathrm{L}}$ equals unity within $10^{-5}$ for the $15$ modes at each flux whose eigenvalues lie on the loop $a_1(k)$ for $s=1$ and at $a_0$ for $s=0$ [Figs.~\ref{fig:n2-weights}(d) and \ref{fig:n2-weights}(e); the modes at $a_0$ are hidden beneath the diamond].

These distributions follow from the escape and return processes described by the blocks in Eq.~\eqref{n2:block}. Let $(r_{\mathrm{pair}},r_{\mathrm{sc}})^T$ and $(l_{\mathrm{pair}},l_{\mathrm{sc}})$ denote the right and left eigenvectors of $X_s(k)$ with an eigenvalue $z\notin\operatorname{spec}D_s(k)$, decomposed into their close-pair and scattering components. The block equations give
\begin{equation*}
 r_{\mathrm{sc}}=(zI-D_s)^{-1}C_sr_{\mathrm{pair}},\qquad
 l_{\mathrm{sc}}=l_{\mathrm{pair}}B_s(zI-D_s)^{-1},
\end{equation*}
so that the scattering components of the right eigenvector are generated by the escape block $C_s$, and those of the left eigenvector by the return block $B_s$. The same relations hold for $T_2(\phi)$ on a finite ring, with the blocks defined by the configurations with $d(m)\leq d_s$ and the remaining ones.

For $s=0$ and $1$, the return block vanishes in the hard-wall limit. This also holds on a finite ring, where a scattering configuration cannot evolve into an adjacent one either. A left eigenvector whose eigenvalue belongs to the adjacent block therefore has no scattering component, which expresses the autonomous evolution of the adjacent-pair component discussed in Sec.~\ref{sec:two-particle}. The escape, in contrast, is strong: at $J\tau=1$, an adjacent pair separates in each cycle with probability $1-a_1(0)\simeq0.52$ for $s=1$ and $1-a_0\simeq0.90$ for $s=0$. The scattering configurations into which the pair decays then carry most of the weight of the right eigenvector. Conversely, the right eigenvectors of the scattering modes have no adjacent component, whereas their left eigenvectors do, and their $\chi_\alpha^{\mathrm{L}}$ increases as their eigenvalues approach those of the adjacent block.

For $s=2$, the escape is weak. In the hard-wall limit at $J\tau=1$, a pair with $q=1$ or $q=2$ leaves the close-pair region in each cycle with probability $0.11$ or $0.20$, respectively. In addition, the pair eigenvalue of $X_2(k)$ on the loop with negative real part is separated from the scattering dispersion $\lambda_{\mathrm{sc}}(k,p)$ of the same $k$ in Eq.~\eqref{n2:scattering-dispersion} by more than $0.13$. The right eigenvectors on this loop therefore have only a small scattering component. On the loop with positive real part, $\chi_\alpha^{\mathrm{R}}$ decreases toward the right end of the loop [Fig.~\ref{fig:n2-weights}(c)], where the loop approaches the scattering continuum of the same momentum. A scattering configuration with $q=3$, on the other hand, returns to the close-pair region with probability $0.24$ [Eq.~\eqref{n2:return-element}], and this return gives the left eigenvectors a larger scattering component.

The pair loops for $s=2$ are thus characterized by large $\chi_\alpha^{\mathrm{R}}$, and the pair loop for $s=1$ by $\chi_\alpha^{\mathrm{L}}=1$.

\subsection{Hard-wall spectra and adjacent-pair dynamics}
\label{app:n2-hardwall-spectra}

\begin{figure*}[!t]
 \centering
 \includegraphics[width=\textwidth]{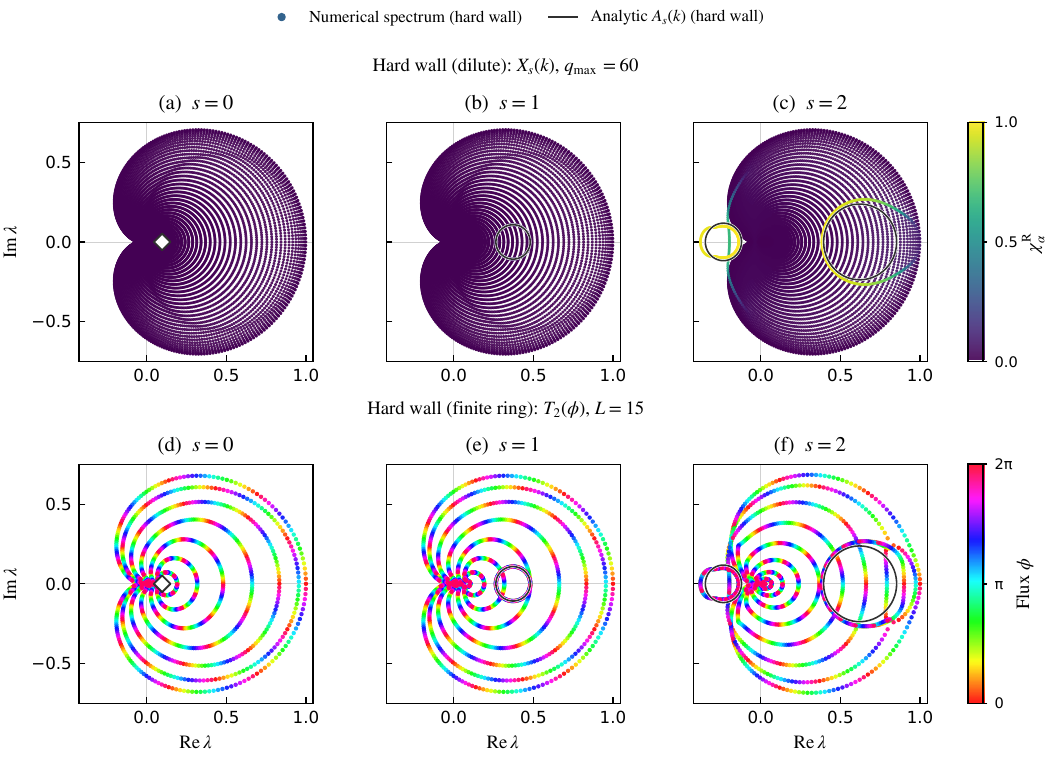}
 \caption{Two-particle spectra in the hard-wall limit $V/J\to\infty$
 at $J\tau=1$. Columns correspond to $s=0,1,2$, respectively.
 (a)--(c) All eigenvalues of the Bloch matrix $X_s(k)$ for the infinite lattice, truncated to $1\leq q\leq60$, at 241 uniformly spaced momenta $k\in[0,2\pi)$. Color gives the normalized right-eigenvector weight at $q\leq\max(1,s)$, the counterpart of $\chi_\alpha^{\mathrm{R}}$ in Eq.~\eqref{n2:pair-weight} for $X_s(k)$, which does not exceed $0.12$ in (a) and (b).
 (d)--(f) All 105 eigenvalues of the exact hard-wall finite-ring configuration matrix $T_2(\phi)$ at $L=15$ and 21 uniformly spaced fluxes $\phi\in[0,2\pi)$, colored by $\phi$.
 The dark-gray diamond and thin solid curves show the analytical close-pair spectra $a_0$, $a_1(k)$, and $\operatorname{spec}A_2(k)$, respectively, for the infinite lattice.
 All matrices are diagonalized in double precision, with the displacement sums in (a)--(c) truncated at $\ell\leq30$.}
 \label{fig:n2-hardwall-spectra}
\end{figure*}

Figure~\ref{fig:n2-hardwall-spectra} supplements Fig.~\ref{fig:n2-finite-spectra} with the two-particle spectra in the hard-wall limit. Panels (a)--(c) compare the analytical close-pair spectra of $A_s(k)$ directly with all eigenvalues of the complete relative-coordinate matrix $X_s(k)$. As in Figs.~\ref{fig:n2-weights}(a)--\ref{fig:n2-weights}(c), the right-eigenvector weight at short distances is close to unity on the negative pair loop for $s=2$, whereas it does not exceed $0.12$ for $s=0$ and $1$.
To display the response to an inserted flux separately from the Bloch momentum dependence, panels (d)--(f) show the full finite-ring $T_2(\phi)$ spectrum in the hard-wall limit at $L=15$, with color denoting $\phi$, together with the eigenvalues of $A_s(k)$. The finite ring retains all particle separations, whereas $X_s(k)$ in Eq.~\eqref{n2:bloch-limit} is defined on the infinite lattice.

\subsection{A localized pair mode for \texorpdfstring{$s=2$}{s=2}}
\label{app:n2-localized-pair}

Here we present the localization profiles, finite-size spectra, and finite-ring flux estimates for the $s=2$ pair mode discussed in Sec.~\ref{sec:two-particle}.

\begin{figure*}[!t]
 \centering
 \includegraphics[width=0.75\textwidth]{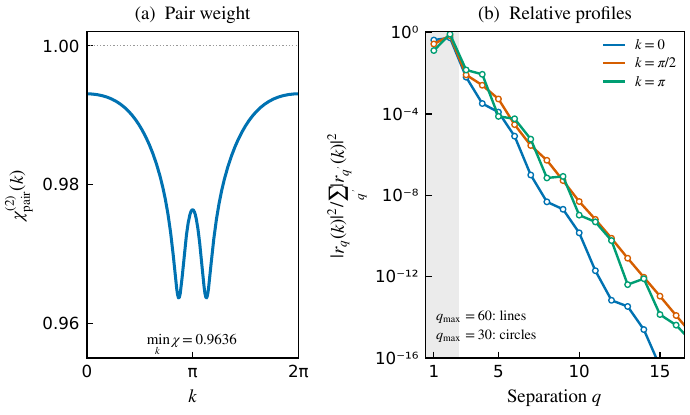}
 \caption{Relative-coordinate localization of the pair mode on the infinite lattice for $s=2$ in the hard-wall limit
 at $J\tau=1$.
 (a) Short-distance weight $\chi_{\mathrm{pair}}^{(2)}(k)=\sum_{q=1}^{2}|r_q(k)|^2$ of the normalized right pair eigenvector, $\sum_{q=1}^{q_{\max}}|r_q(k)|^2=1$. The weight remains close to unity throughout the loop.
 (b) Relative-coordinate probabilities $|r_q(k)|^2$ at $k=0,\pi/2,\pi$ on a logarithmic scale.
 Open circles ($q_{\max}=30$) and lines ($q_{\max}=60$) overlap over the displayed range, demonstrating convergence of the localized profile. The pair loops in Fig.~\ref{fig:n2-localized-pair} also coincide at the two cutoffs on the 241-point momentum mesh. The eigenvectors are computed in double precision with displacements up to $\ell=30$.}
 \label{fig:n2-pair-localization}
\end{figure*}

Diagonalization of $X_2(k)$ including the scattering coordinates yields a smooth pair loop that winds clockwise once around a negative real reference point $\xi_-=-0.3$ in its interior [Fig.~\ref{fig:n2-localized-pair}]. Coupling to the scattering sector deforms the loop but preserves this winding. The short-distance weight of the right eigenvector stays close to unity throughout the loop [Fig.~\ref{fig:n2-pair-localization}(a)], and the remaining relative-coordinate tail decays rapidly. Both the loop and the localization profile converge as the relative-coordinate cutoff is increased from $q_{\max}=30$ to $60$ [Fig.~\ref{fig:n2-pair-localization}(b)].
Together, these observations support a localized pair excitation whose spatial extent in the relative coordinate remains finite as $L\to\infty$. The mode is a decaying excitation of the feedback channel, rather than a stationary two-particle bound state.

\begin{figure}[tbp]
 \centering
 \includegraphics[width=\linewidth]{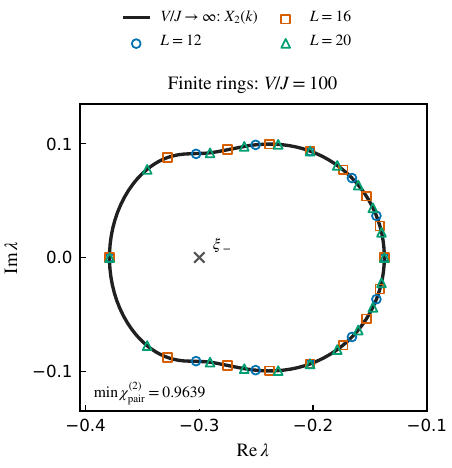}
 \caption{Finite-barrier pair spectra for
 $s=2$ at $J\tau=1$.
 The negative pair branch of the full hard-wall $X_2(k)$ with $q_{\max}=60$ is overlaid with the $L$ pair eigenvalues of the finite-ring transition matrix $T_2(0)$ for $V/J=100$ and $L=12,16,20$.
 The short-distance weights of the right eigenvectors remain close to unity on these branches; the cross marks $\xi_-=-0.3$. All matrices are diagonalized in double precision.}
 \label{fig:n2-finite-flux}
\end{figure}

Finite-size calculations with large but finite barriers confirm the same structure [Fig.~\ref{fig:n2-finite-flux}]. At $V/J=100$ and $J\tau=1$, each tested ring with $L=12,16,20$ contains $L$ eigenvalues on the negative pair loop. Increasing $L$ gives a denser sampling of approximately the same curve, while the modes remain concentrated at short particle distances. The preservation of both the curve and its relative-coordinate localization identifies the loop with an emergent pair quasiparticle.

The flux--momentum relation $k\to k-2\phi/L$ used in Sec.~\ref{sec:two-particle} relies on the displacement $2\ell+q'-q$ of a transition on the infinite lattice. For the finite-ring blocks in Eq.~\eqref{n2:finite-blocks}, this relation has a correction. Again taking an odd ring $L=2Q+1$ and defining $[G_L(\phi)]_{qq}=e^{iq\phi/L}$, which implements the phase rotation of the relative coordinate, we have
\begin{align}
 X_{s,L}(k,\phi)
 &=G_L(\phi)X_{s,L}(k-2\phi/L,0)G_L(\phi)^{-1}\notag\\
 &\quad+\Delta_{s,L}(k,\phi).
 \label{n2:flux-bloch}
\end{align}
The definition of the finite-ring Bloch matrix for arbitrary real $k$ is given in Appendix~\ref{app:n2-flux-bound}. Let $\Pi_r$ project onto input separations $q\leq r\leq Q$. At fixed $r$ and feedback time, the induced column-sum norm obeys
\begin{equation}
 \sup_{k,\phi}\|\Delta_{s,L}(k,\phi)\Pi_r\|_1
 \leq C_{\mu,r,J\tau}e^{-\mu L/2},
 \label{n2:main-flux-bound}
\end{equation}
for any fixed $\mu>0$, with a prefactor independent of $L$ and $V$. The proof and the corresponding even-ring estimate are given in Appendix~\ref{app:n2-flux-bound}. Thus the flux--momentum relation is exponentially accurate on short-distance inputs. It is not uniformly accurate on the entire scattering space, because enforcing $q\leq L/2$ can switch which particle defines the origin $R$.

For a pair mode with a uniformly exponentially decaying relative-coordinate tail, this estimate also controls the flux--momentum relation on that mode. It provides the finite-ring correction underlying Eq.~\eqref{n2:pair-winding}.

In the direct finite-ring calculation quoted in Sec.~\ref{sec:two-particle} ($L=15$, $V/J=1000$, and $J\tau=1$), the continuously tracked phase of $\det[T_2(\phi)+0.3I]$ for the full $105\times105$ matrix changes by $4\pi$ over a flux cycle, while the smallest singular value remains nonzero along the sampled path. Thus the pair topology is also visible in the full-channel invariant in this calculation.

\subsection{Finite-ring flux relation and exponential error bound}
\label{app:n2-flux-bound}

The momentum shift derived on the infinite lattice is not exact for the finite-ring matrix with $q\leq L/2$. We bound its error on inputs with $q\leq r<L/2$. The estimate includes paths that wind around the ring and changes in which particle defines $R$ when enforcing $q\leq L/2$.

For $L=2Q+1$, use the coordinates $(R,q)$ and translations $-Q\leq\ell\leq Q$ of Eq.~\eqref{n2:finite-blocks}.
Substituting Eq.~\eqref{eq:configuration-reduction} into that equation gives
\begin{align}
 A_q^\phi(\ell,q')&=\bra{\ell,q'}U_{0,q}(\phi)\ket{0,q},\notag\\
 [X_{s,L}(k,\phi)]_{q'q}
 &=\sum_{\ell=-Q}^{Q}e^{-ik\ell}
 A_q^\phi(\ell,q')A_q^0(\ell,q')^*.
 \label{n2:finite-bloch-def}
\end{align}
At $k_n=2\pi n/L$, this is the exact decomposition used in the main text.
Equation~\eqref{n2:finite-bloch-def} also defines these matrices for arbitrary real $k$, since $k_n-2\phi/L$ generally differs from the allowed momenta $2\pi n/L$.
Use $G_L$ and $\Delta_{s,L}$ as defined in Eq.~\eqref{n2:flux-bloch}, and set
\begin{equation}
 \Pi_r=\sum_{q=1}^r\ket{q}\bra{q}.
\end{equation}
For $1\leq r\leq Q$, write $D=Q+1-r$ and $\varepsilon_D(a)=\sum_{n=D}^{\infty}a^n/n!$. Then
\begin{align}
 \sup_{k,\phi\in\mathbb R}
 \|\Delta_{s,L}(k,\phi)\Pi_r\|_1
 &\leq2\varepsilon_D(4|J|\tau),\notag\\
 \sup_{k,\phi\in\mathbb R}
 \|\Delta_{s,L}(k,\phi)\Pi_r\|_2
 &\leq2\sqrt r\,\varepsilon_D(4|J|\tau).
 \label{n2:finite-flux-bound}
\end{align}
Here $\tau\geq0$, the norms are the induced column-sum and spectral norms, and the bounds are uniform in real finite $V$. All output separations are retained. Thus $r\geq\max(1,s)$ includes both the short-distance block and its outgoing transitions.

\paragraph{Proof of the finite-ring bound.}
Start the particles at sites $0$ and $q$, with $q\leq r$, on a ring of $L=2Q+1$ sites. As long as the separation along the original arc stays at most $Q$, the first particle continues to define the origin $R$. Reaching a separation of $Q+1$ takes at least $D=Q+1-r$ hops, since each nearest-neighbor hop changes the separation by one.
For a path of $n<D$ hops, let $x_1,x_2$ be the final positions obtained by counting hops on the integer line. Exclusion preserves the order of the particles, so
\begin{equation}
 |x_1|+|x_2-q|\leq n,\qquad
 1\leq x_2-x_1\leq q+n\leq Q.
 \label{n2:short-history-geometry}
\end{equation}
Both positions lie in $[-Q,Q]$, so the final configuration has $\ell=x_1$ and $q'=x_2-x_1$. The total displacement of the two particles is $x_1+(x_2-q)=2\ell+q'-q$. Each rightward hop contributes $e^{i\phi/L}$ and each leftward hop its inverse, so all such paths to the same output acquire the same phase. In the Fourier sum,
\begin{equation*}
 e^{-ik\ell}e^{i\phi(2\ell+q'-q)/L}
 =e^{-i(k-2\phi/L)\ell}e^{i(q'-q)\phi/L}.
\end{equation*}
The first factor gives the momentum shift and the second gives the diagonal conjugation by $G_L(\phi)$ in Eq.~\eqref{n2:flux-bloch}. Thus only paths with at least $D$ hops can contribute to the error.

To bound their amplitudes, write the conditional Hamiltonian as $H_{0,q}(\phi)=D_q+T_\phi$, with diagonal potential $D_q$ and hopping operator $T_\phi$. In the interaction picture of $D_q$, each hopping term still moves one particle by one site and $\|e^{itD_q}T_\phi e^{-itD_q}\|_2=\|T_\phi\|_2\leq4|J|$. The ordered time integrals for $n$ hops have volume $\tau^n/n!$. Hence the $n$th Dyson term has norm at most $(4|J|\tau)^n/n!$, uniformly in $V$ and $\phi$. Summing from $n=D$ gives the tail bound $\varepsilon_D(4|J|\tau)$.

Let $u_q(\phi)=U_{0,q}(\phi)\ket{0,q}$ be the vector of output amplitudes. Let $M_q(\phi)$ multiply its $(\ell,q')$ component by $e^{i\phi(2\ell+q'-q)/L}$. The contributions with fewer than $D$ hops agree in $u_q(\phi)$ and $M_q(\phi)u_q(0)$. Each of the two remaining tails obeys the bound above, giving
\begin{equation}
 \|u_q(\phi)-M_q(\phi)u_q(0)\|_2
 \leq2\varepsilon_D(4|J|\tau).
\end{equation}
To obtain column $q$ of $\Delta_{s,L}$, multiply this difference componentwise by $u_q(0)^*$ and sum over $\ell$ with weight $e^{-ik\ell}$ as in Eq.~\eqref{n2:finite-bloch-def}. By the triangle inequality and Cauchy--Schwarz, the absolute column sum is bounded by $\|u_q(\phi)-M_q(\phi)u_q(0)\|_2\,\|u_q(0)\|_2$. The last factor is one by unitarity. Taking the maximum over $q\leq r$ proves the column-sum bound in Eq.~\eqref{n2:finite-flux-bound}. The projected matrix has at most $r$ nonzero columns. Its spectral norm is at most its Frobenius norm, which is at most $\sqrt r$ times the largest absolute column sum.

For $a\geq0$ and any $\mu>0$,
\begin{equation}
 \varepsilon_D(a)\leq e^a\frac{a^D}{D!},\qquad
 \varepsilon_D(a)\leq e^{ae^\mu-\mu D}.
 \label{n2:tail-estimates}
\end{equation}
The first inequality follows by setting $n=D+m$ and using $(D+m)!\geq D!m!$. For the second, multiply each term with $n\geq D$ by $e^{\mu(n-D)}\geq1$ and sum the exponential series. Substituting $D=(L+1)/2-r$ gives
\begin{equation}
 \|\Delta_{s,L}(k,\phi)\Pi_r\|_1
 \leq 2\exp\left[4|J|\tau e^\mu-
 \mu\left(\frac{L+1}{2}-r\right)\right].
 \label{n2:explicit-exponential}
\end{equation}
At fixed $J\tau$ this decays exponentially in $L$ for fixed $r$ or for $r\leq\alpha L$ with fixed $\alpha<1/2$.

In the hard-wall limit, the hopping acts within the subspace with the initial number of particles on barrier sites. This number is zero except for $s=0$, $q=1$, when one barrier is occupied and its onsite phase cancels in the product of amplitudes in Eq.~\eqref{n2:finite-bloch-def}. In each subspace the projected hopping still connects nearest neighbors and has norm at most $4|J|$, so the same bound applies.

\paragraph{Fourier blocks on even rings.}
On a ring of $L=2Q$ sites, the number $L_q$ of distinct origins at separation $q$ equals $L$ for $1\leq q<Q$. At $q=Q$, the origins $R$ and $R+Q$ give the same occupied sites, so $L_Q=Q$. For a vector $v$ on the occupation configurations, the normalized Fourier transform is
\begin{equation*}
 \widetilde v_n(q)=\frac{1}{\sqrt{L_q}}
 \sum_{R=0}^{L_q-1}e^{-ik_nR}v(R,q),\qquad k_n=\frac{2\pi n}{L},
\end{equation*}
with $0\leq n<L$ and $e^{ik_nL_q}=1$. At $q=Q$ the allowed momenta are $2\pi m/Q=k_{2m}$ for $m=0,\ldots,Q-1$. The block dimension is therefore $Q$ for even $n$ and $Q-1$ for odd $n$. Summing over the $L_{q'}$ distinct final origins gives the even-ring form of Eq.~\eqref{n2:finite-blocks},
\begin{equation}
 [X_{s,L}(k_n,\phi)]_{q'q}
 =\sqrt{\frac{L_q}{L_{q'}}}
 \sum_{\ell=0}^{L_{q'}-1}e^{-ik_n\ell}
 [T_2(\phi)]_{(\ell,q'),(0,q)}.
 \label{n2:even-finite-blocks}
\end{equation}
The prefactor follows from the Fourier normalizations at $q$ and $q'$.

For the error estimate on rings of either parity, retain only $1\leq q,q'\leq r\leq\lfloor(L-1)/2\rfloor$. Each retained separation then has $L$ distinct origins. Extend this $r\times r$ block to real $k$ using the signed displacements $-\lfloor(L-1)/2\rfloor\leq\ell\leq\lfloor L/2\rfloor$ in the Fourier sum.
Its residual obeys Eq.~\eqref{n2:finite-flux-bound} with $D=\lfloor(L+1)/2\rfloor-r$. The preceding short-history argument never reaches a configuration with $q=L/2$, and discarding output rows can only decrease the column-sum bound.

\paragraph{Widely separated particles and localized pairs.}
At the largest separation $q=Q$ on an odd ring, a single hop can change which particle defines the origin. For example, if the particles start at $0$ and $Q$ and the second moves to $Q+1$, the shorter arc now starts at $Q+1\equiv -Q\pmod L$. The final labels are $\ell=-Q$ and $q'=Q$. The actual displacement is one site, whereas $2\ell+q'-q=-2Q=1-L$.

To see how this affects the matrix, take the hard-wall model with $Q>\max(s,1)$, $k=0$, and $\phi=\pi$. The two particles move in separate intervals of lengths $Q-1$ and $Q$. Write $w_a^{[M]}=|g^{[M]}_{a+1,1}(\tau)|^2$ for the probability of moving $a$ sites from the end of an interval of length $M$. There are two ways to end at separation $q'=Q$. Equal displacements preserve the origin convention and give the predicted phase. For displacements $a$ and $a+1$, the second particle becomes the origin at $\ell=a-Q$. The actual displacement $2a+1$ then exceeds the predicted $2\ell$ by $L$. At $\phi=\pi$ the two phases have opposite signs, so each such term enters the difference twice. Summing gives
\begin{equation}
 [\Delta_{s,L}(0,\pi)]_{QQ}
 =2\sum_{a=0}^{Q-2}w_a^{[Q-1]}w_{a+1}^{[Q]}
 e^{i\pi(2a+1)/L}.
\end{equation}
At fixed $\tau$, the hopping tail bounds large displacements uniformly in $L$, so the limit can be taken term by term. The sum tends to $2\sum_{a\geq0}|g^+_{a+1,1}(\tau)|^2|g^+_{a+2,1}(\tau)|^2$, which is positive at generic feedback times. Both $k=0$ and the shifted momentum $-2\pi/L$ lie on the finite-ring grid. Thus the unrestricted matrix error can persist as $L\to\infty$.

For a localized pair, split its normalized relative-coordinate vector as $v=\Pi_r v+(I-\Pi_r)v$. Suppose its tail satisfies $\|(I-\Pi_r)v\|_2\leq C e^{-\kappa r}$ with $C,\kappa>0$ uniform in $L$ and the momenta and fluxes considered. Equation~\eqref{n2:finite-flux-bound} controls the first component. For the tail, Cauchy--Schwarz in Eq.~\eqref{n2:finite-bloch-def} bounds each absolute column sum of $X_{s,L}$ by one. Its Frobenius norm is therefore at most $\sqrt Q$, and Eq.~\eqref{n2:flux-bloch} gives $\|\Delta_{s,L}\|_2\leq2\sqrt Q$. Combining the two bounds gives
\begin{align}
 \|\Delta_{s,L}v\|_2
 &\leq2\sqrt r\,\varepsilon_{Q+1-r}(4|J|\tau)\notag\\
 &\quad+2C\sqrt Q\,e^{-\kappa r}.
 \label{n2:localized-flux-bound}
\end{align}
At fixed $J\tau$, taking $r=\lfloor\alpha L\rfloor$ with $0<\alpha<1/2$ makes both terms exponentially small in $L$. This conclusion uses the tail estimate for increasing $r$.

On the infinite lattice the displacement formula holds for every path, which gives $W_{\mathrm{pair}}=-2\nu_{\mathrm{pair}}$ for a point-gapped pair band as in Eq.~\eqref{n2:pair-winding}. On a finite ring, Eq.~\eqref{n2:localized-flux-bound} bounds the action of the correction on a localized right mode. Since $X_{s,L}$ can be nonnormal, control of its eigenvalues and spectral projections requires additional information. The same winding follows if the finite-ring pair band can be deformed continuously into the sampled infinite-lattice band while remaining isolated and keeping its point gap open. Stability as $L$ grows also requires uniform control of the corresponding resolvent. The full finite-ring windings in the main text were computed directly from Eq.~\eqref{eq:configuration-reduction}.

\subsection{Feedback-time-driven point-gap transitions}
\label{sec:n2-transitions}
\label{app:n2-transitions}

The feedback duration controls both the propagation and survival of a close pair. To identify a topological transition, the reference point $\xi$ must be held fixed while this parameter is varied. On the infinite lattice in the hard-wall limit, the local kernels depend on $J$ and $\tau$ only through the product $J\tau$. We define the close-pair Bloch winding and its point gap by
\begin{align}
 \nu_{A_s}(\xi;J\tau)
 &=\frac{1}{2\pi i}\int_0^{2\pi}\!dk\,
   \partial_k\log\det[A_s(k;J\tau)-\xi I],\notag\\
 \delta_{A_s}(\xi;J\tau)
 &=\min_k\sigma_{\min}[A_s(k;J\tau)-\xi I],
 \label{n2:pair-transition-diagnostic}
\end{align}
where $\sigma_{\min}$ is the smallest singular value. The winding can change only when $\delta_{A_s}=0$. 

For $s=1,2$, every close-pair displacement satisfies $\ell\geq0$. Consequently, with $[P_s^{(\ell)}]_{q'q}=p^{(\ell)}_{q'\leftarrow q}$, the function
\begin{equation}
 F_s(z;J\tau,\xi)=
 \det\left[\sum_{\ell\geq0}P_s^{(\ell)}(J\tau)z^\ell-\xi I\right]
 \label{n2:pair-transition-polynomial}
\end{equation}
is analytic on and inside the unit circle. Finite-time hopping tails ensure convergence of this series. Since $z=e^{-ik}$ traverses the circle clockwise, the argument principle gives $\nu_{A_s}=-\#\{z:F_s(z)=0,\ |z|<1\}$, with multiplicity. Changing the feedback time moves these zeros through $|z|=1$ and therefore provides a direct mechanism for the transition.

\begin{figure*}[tbp]
 \centering
 \includegraphics[width=\textwidth]{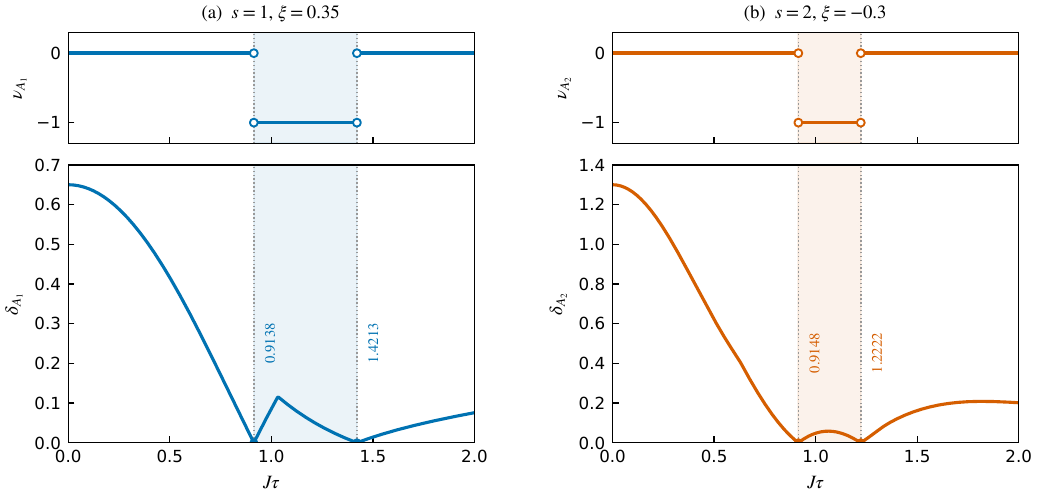}
 \caption{Feedback-time-driven point-gap transitions of the hard-wall close-pair blocks on the infinite lattice. (a) $A_1(k)$ at fixed $\xi_+=0.35$; (b) $A_2(k)$ at fixed $\xi_-=-0.3$. Upper panels show $\nu_{A_s}$, and lower panels show the smallest-singular-value gap $\delta_{A_s}$ of Eq.~\eqref{n2:pair-transition-diagnostic}. Shading marks the intervals with winding $-1$; open markers exclude the gap-closing times, where the winding is undefined. The critical times are obtained by solving the determinant equation at the momenta stated in the text. The time scan uses 401 values of $J\tau$ in $[0,2]$; winding checks with 1024 and 2048 momentum intervals agree, and increasing the displacement cutoff from 30 to 40 leaves the quoted critical times unchanged. These are close-pair results; the $s=2$ block omits excursions into the scattering sector.}
 \label{fig:n2-transitions}
\end{figure*}

Figure~\ref{fig:n2-transitions} shows two examples over $0\leq J\tau\leq2$. 
For $s=1$ and $\xi_+=0.35$, the two numerical critical times $J\tau\simeq0.913779$ and $1.421327$ solve $a_1(\pi)=\xi_+$ and $a_1(0)=\xi_+$, respectively.
The winding is $-1$ between these values and zero on the remaining parts of the displayed interval; it is undefined at the two closures. Because $B_1=0$ in the hard-wall limit, this is an exact transition of the autonomous adjacent-pair component. Its associated quotient winding $W_{\mathrm{pair}}^{\mathrm{quot}}=-2\nu_{A_1}$ changes as $0\to2\to0$ with the convention of Eq.~\eqref{n2:pair-winding}, even though a full-channel point gap can be absent.

For $s=2$ at $\xi_-=-0.3$, the close-pair block similarly has $\nu_{A_2}=-1$ between the critical times $J\tau\simeq0.914819$ and $1.222181$. The winding is zero elsewhere in $0\leq J\tau\leq2$. Both critical times satisfy $\det[A_2(\pi)-\xi_-I]=0$. These critical times apply only to the winding of $A_2(k)$, since the pair loop of $X_2(k)$ is determined by the effective matrix $A_{2,\mathrm{eff}}(k,z)$ in Eq.~\eqref{n2:pair-effective}.

\subsection{Non-Bloch pair equation and open-chain spectrum for \texorpdfstring{$s=2$}{s=2}}
\label{app:n2-nonbloch}

Allowing the Bloch factor $\beta=e^{-ik}$ in Eq.~\eqref{n2:bloch} to leave the unit circle gives bulk right modes $r(R,q)=\beta^{-R}u_q$. For $0<|\beta|<1$ the envelope grows toward the right end.
The separation $q$ is unbounded on the infinite lattice, so we first restrict $1\leq q\leq Q$ so that the full and scattering blocks have ordinary finite-dimensional determinants. At fixed $z$, the spatial roots solve $F_Q(\beta,z)=\det[A_{2,\mathrm{eff}}(\beta,z)-zI_2]=0$. Where $zI-D_2(\beta)$ is invertible, the Schur identity gives
\begin{equation}
 F_Q(\beta,z)=\frac{\det[X_2(\beta)-zI_Q]}{\det[D_2(\beta)-zI_{Q-2}]}.
 \label{n2:nonbloch-determinant}
\end{equation}
At a zero of the denominator the full block equations determine whether a mode exists. On the unit circle, fix $z=\xi$ in a point gap of both $X_2$ and $D_2$ for all $k$. The determinant windings as $k$ runs from $0$ to $2\pi$ then obey $\nu_{\mathrm{eff}}=\nu_X-\nu_D$. At $J\tau=1$ and $\xi_-=-0.3$ we find $\nu_X=-1$ and $\nu_D=0$ for $Q=30,60$ ($0\leq\ell\leq30$, 256 equally spaced momenta). The remaining bands have zero net winding here, so $\nu_{\mathrm{eff}}$ equals the winding of the negative pair loop.

For a chain with $d$ internal states, hopping range $r$ in both directions, and nonsingular outer hopping matrices, boundary matching selects the generalized Brillouin zone (GBZ) where the two central spatial roots, ordered by modulus, satisfy $|\beta_{dr}|=|\beta_{dr+1}|$~\cite{OtsukaYokomizo2026}. Here finite-time propagation permits arbitrarily large displacements $\ell$ in one cycle. Restricting the displacement sum to $|\ell|\leq\ell_{\max}$ makes $X_2(\beta)$ a matrix Laurent polynomial. The spatial root count then follows from the full $Q$-component determinant in Eq.~\eqref{n2:nonbloch-determinant}.
A GBZ calculation requires convergence in both cutoffs on the candidate contour, since each displacement carries the weight $\beta^\ell$. Moreover, impenetrable barriers allow only $\ell\geq0$, so the usual two-sided root count does not apply even after truncation.

The physical zero-flux open-chain matrix $T_2^{\mathrm{OBC}}$ can be treated exactly without either cutoff. Each conditional propagator is evaluated on the open chain, so all four blocks entering Eq.~\eqref{n2:pair-effective} include the ends.
For impenetrable barriers, the position of the leftmost particle satisfies $R'\geq R$. When $R'=R$ and $q\geq3$, the barrier between the particles also enforces $q'\geq q$. Ordering configurations by $(R,q)$ therefore gives a block triangular matrix. With $M=L-R$, its characteristic polynomial is
\begin{align}
 \det(zI-T_2^{\mathrm{OBC}})
 &=(z-1)\prod_{M=3}^{L}\det(zI_2-S_M)\notag\\
 &\quad{}\times\prod_{M=4}^{L}\prod_{q=3}^{M-1}(z-d_{M,q}).
\end{align}
The factor $z-1$ comes from the pair occupying the last two sites. The $2\times2$ block $S_M$ describes $q,q'=1,2$ at fixed $R$ and is given by Eq.~\eqref{n2:close-kernel} with $\ell=0$ and $g^+$ replaced by $g^{[M]}$. For $q\geq3$, keeping both $R$ and $q$ fixed requires each particle to return to the first site of its interval, giving $d_{M,q}=|g^{[q-1]}_{11}g^{[M-q]}_{11}|^2$. Since $g^{[M]}$ is symmetric, $S_M$ is real symmetric. Thus the stochastic matrix $T_2^{\mathrm{OBC}}$ and the corresponding channel sector have spectra in $[-1,1]$ for every real $\tau$.

The OBC spectra for $s=0,1$ are also real in the hard-wall limit. For $s=1$, the ordering by $(R,q)$ makes the matrix fully triangular, because $R'\geq R$ still holds and $R'=R$ now implies $q'\geq q$ for all $q$. For $s=0$, a separated pair cannot become adjacent again, and an adjacent pair remains adjacent only if neither particle moves. Placing the adjacent configurations before those with $q\geq2$, which are ordered by $(R,q)$, again gives a triangular matrix. The eigenvalues for $s=0,1$ are therefore the diagonal elements, namely the probabilities that a configuration is unchanged after one cycle.

Every return from scattering advances $R$, so it changes the periodic pair loop but enters only off-diagonal $R$ blocks on the open chain. In the bulk symbol this gives $B_2(\beta)=O(\beta)$ as $\beta\to0$. Thus $A_{2,\mathrm{eff}}(\beta=0,z)$ equals the zero-displacement block $\lim_{M\to\infty}S_M$ wherever the resolvent exists.
At $J\tau=1$ its two eigenvalues, $-0.221360$ and $0.590791$, are the accumulation values of the open-chain pair factors. The factors at fixed $M$ retain their boundary-dependent roots for all $L\geq M$. The identification at $\beta=0$ uses strictly one-way motion. At finite $V$, backward steps are possible and the corresponding GBZ remains to be determined.

\section{Derivations for feedback near half filling}
\label{app:half-filling}

\subsection{Cluster structure and local transitions}
For a measured configuration $m$, let $B_m=\{j:b_j(m)=1\}$ and $Q_m=\prod_{j\in B_m}(1-n_j)$. The hard-wall Hamiltonian is the restriction of $Q_mH_JQ_m$ to $\operatorname{im}Q_m$, where $H_J$ is the hopping term in Eq.~\eqref{half:rule}. The $M(m)$ empty barriers split the ring into open intervals. Every interval initially contains at least one particle and conserves its particle number during the feedback evolution. At the next measurement, each interval therefore still contains an occupied cluster, and clusters in different intervals remain separated. Hence
\begin{equation}
 [T_N(\phi)]_{am}=0\quad\text{if }M(a)<M(m),
 \label{half:monotonicity}
\end{equation}
which establishes the triangular decomposition for every flux. No transition leaves the maximal-cluster sector $\mathcal R$, although special revival times can produce additional invariant configuration sectors outside it.

For a configuration in $\mathcal R$, order the particle positions as $x_1<\cdots<x_N$ and set $x_{N+1}=x_1+L$. The gap between particles $i$ and $i+1$ contains $g_i=x_{i+1}-x_i-1\geq1$ empty sites and hence $g_i-1$ bonds of type $00$. Summing over the gaps gives $L-2N$ such bonds. Distinguishing one particle gives $L$ choices of its position and $\binom{L-N-1}{N-1}$ positive compositions of the $L-N$ holes into $N$ gaps. Dividing by the $N$ choices of marked particle yields
\begin{equation}
 D_{\mathcal R}=\frac{L}{N}\binom{L-N-1}{N-1}
 =\frac{L}{L-N}\binom{L-N}{N}.
 \label{half:invariant-dimension}
\end{equation}
This gives $D_{\mathcal R}=2,L,L^2/4$ for zero, one, and two excess holes, respectively.

The last empty site in each gap is a barrier, so the interval starting at $x_i$ has $g_i$ sites and contains one particle. For a rightward displacement $d=0,\ldots,g-1$, define
\begin{equation}
 Q_g(d)=\left|[e^{-i\tau h_g}]_{d+1,1}\right|^2,
 \quad (h_g)_{rs}=J(\delta_{r,s+1}+\delta_{r,s-1}).
 \label{half:local-kernel}
\end{equation}
The conditional evolution factorizes over the intervals. The kernels required for at most two excess holes are
\begin{align}
 Q_1&=(1),\qquad Q_2=(q,p),\notag\\
 Q_3&=(a,r,b),\notag\\
 a&=\frac{[1+\cos(\sqrt2J\tau)]^2}{4},\qquad
 b=\frac{[1-\cos(\sqrt2J\tau)]^2}{4},\notag\\
 r&=\frac{\sin^2(\sqrt2J\tau)}{2},
 \label{half:local-probabilities}
\end{align}
where $q=\cos^2(J\tau)$ and $p=\sin^2(J\tau)$. If particle $i$ moves $d_i$ sites to the right, the updated gap is $g_i'=g_i+d_{i+1}-d_i$, with $d_{N+1}=d_1$. Two separated defects activate two dimers and give at most four outputs, while two defects in the same gap activate one trimer and give at most three.

\subsection{Flux insertion and the transient cycle}
A uniform hopping phase can be gauged away on each open interval. Its propagator acquires the phase $e^{i\phi d/L}$ for a rightward displacement $d$. Consequently,
\begin{equation}
 [T_{\mathcal R}(\phi)]_{am}
 =\sum_{\boldsymbol d:m\to a}
   \prod_i Q_{g_i}(d_i)e^{i\phi\sum_i d_i/L}.
 \label{half:flux-kernel}
\end{equation}
Displacements count a rightward boundary hop $L-1\to0$ as $+1$ before summation. Their difference from the change in the sum of site coordinates is an integer multiple of $L$. Thus
\begin{equation}
 T_{\mathcal R}(2\pi)=G_{\mathcal R}T_{\mathcal R}(0)G_{\mathcal R}^{-1},
 \quad (G_{\mathcal R})_{mm}=e^{2\pi i\sum_j jm_j/L},
 \label{half:flux-endpoint}
\end{equation}
and the characteristic determinant closes over one flux cycle. The same argument applies to the full hard-wall matrix using coordinates that increase along each interval without reduction modulo $L$. At finite barriers, amplitudes of paths winding around the ring must instead be retained in the conditional propagators.

At exact half filling, the $M=N-1$ block contains one adjacent particle pair and one hole defect, and its dimension is $L(N-1)$. Before the defect reaches the particle pair, only the particle immediately to the left of the defect is mobile, with stay and forward probabilities $q$ and $p$. At contact, the trimer evolves from $110$ to $110$, $101$, or $011$ with probabilities $a$, $r$, or $b$. The middle outcome enters an alternating configuration, and the last moves the particle pair right by one site and has total particle displacement two.

One forward contact event followed by $N-2$ ordinary forward events returns the excess gap to the pair, whose position has advanced by one site. Repeating this sequence $L$ times gives one cycle through the entire block, with total particle displacement $LN$. Only the diagonal permutation and this full cycle contribute to the determinant. Writing $\xi=\xi_{\mathrm{PG}}$, one obtains
\begin{align}
 \det[T_{M=N-1}(\phi)-\xi I]
 &=(q-\xi)^{L(N-2)}(a-\xi)^L\notag\\
 &\quad-p^{L(N-2)}b^L e^{iN\phi}.
 \label{half:transient-determinant}
\end{align}
It winds $N$ times if $p^{N-2}b>|q-\xi|^{N-2}|a-\xi|$, and zero times if the inequality is reversed. Equality closes the point gap. For $L=12$, $N=6$, $J\tau=1$, and $\xi=-0.2$ in Fig.~\ref{fig:half-filled-comparison}(d), the first inequality holds, giving a transient-block winding of $+6$.

At zero flux, the relaxation gap for decay out of the $M=N-1$ block is $\Delta=1-\rho$, where $\rho$ is the Perron eigenvalue of $T_{M=N-1}(0)$. Fix $J\tau$ with $p,b,r>0$. The forward cycle makes the block irreducible, so $\rho>\max(q,a)$ for $N>2$. Setting $\xi=\rho$ in Eq.~\eqref{half:transient-determinant} and taking the positive $L$th root gives
\begin{equation*}
 \left(1-\frac{\Delta}{p}\right)^{N-2}
 \left(1-\frac{\Delta}{1-a}\right)=\frac{b}{1-a}.
\end{equation*}
Taking logarithms and using $-\log(1-x)\geq x$ gives $(N-2)\Delta/p\leq\log[(1-a)/b]$. Thus $\Delta=O(L^{-1})$, and expanding the logarithms with $L=2N$ yields
\begin{equation*}
 \Delta=\frac{2p}{L}\log\frac{1-a}{b}+O(L^{-2}).
\end{equation*}

\subsection{Single-defect circle and relaxation}
\label{app:single-defect}
For $L=2N+1$, the sole active gap is a dimer. Its forward update moves the excess hole left by two sites, so oddness of $L$ makes $S$ one cycle of length $L$. Its eigenvalues are the $L$th roots of unity, yielding Eq.~\eqref{half:single-defect-spectrum} and
\begin{equation}
 \det[T_{\mathcal R}(\phi)-\xi I]=(q-\xi)^L+p^L e^{i\phi}.
 \label{half:single-defect-determinant}
\end{equation}
This proves the stated winding. Since $S$ is unitary, $T_{\mathcal R}(\phi)$ is normal. The smallest singular value of its shift by $\xi$ is the distance to its closest eigenvalue. Minimizing over $\phi$ covers the full circle, so the sector point gap is
\begin{equation}
 \delta_{\mathcal R}(\xi)
 :=\min_\phi\sigma_{\min}[T_{\mathcal R}(\phi)-\xi I]
 =\bigl||\xi-q|-p\bigr|.
 \label{half:single-defect-gap}
\end{equation}
At zero flux, the stationary mode has eigenvalue $\lambda_0(0)=1$. For $0<p<1$, Eq.~\eqref{half:single-defect-spectrum} gives $|\lambda_n(0)|^2=1-4pq\sin^2(\pi n/L)$, so the slowest decaying modes have indices $n=1$ and $L-1$. The relaxation gap within $\mathcal R$ is therefore
\begin{align}
 \Delta_{\mathcal R}
 &:=1-\max_{n=1,\ldots,L-1}|\lambda_n(0)|\notag\\
 &=1-\sqrt{1-4pq\sin^2(\pi/L)}
 =\frac{2\pi^2pq}{L^2}+O(L^{-4}).
 \label{half:relaxation-gap}
\end{align}
The numerical size dependence follows this $L^{-2}$ law. Thus relaxation slows as the ring grows, even though the sector point gap at a fixed reference point inside the circle is independent of $L$ and the winding remains one.

\subsection{Exact solution for two excess holes}
\label{app:two-holes}
Let $L=2\ell$, $N=\ell-1$, and $\ell\geq2$. Every configuration in $\mathcal R$ has two excess holes. The sites between them form particle--barrier pairs, so one hole occupies an even site $e$ and the other an odd site $o$. Write their positions as
\begin{equation}
 e=2x,\qquad o=2(x+d)+1\pmod L,
 \label{half:two-hole-coordinates}
\end{equation}
where $x\in\mathbb Z_\ell$ and $d=0,\ldots,\ell-1$. This gives $\mathcal R\simeq\mathbb Z_\ell\times \{0,\ldots,\ell-1\}$ and $D_{\mathcal R}=\ell^2$.
At either endpoint ($d=0,\ell-1$), the holes lie in the same gap, giving three consecutive empty sites. We call this a contact. At interior values of $d$ the holes are separated.

Using the probabilities in Eq.~\eqref{half:local-probabilities}, the nonzero transitions from a separated state are
\begin{equation}
 (x,d)\longrightarrow
 \begin{cases}
 (x,d),&q^2,\\
 (x-1,d+1),&pq,\\
 (x,d-1),&pq,\\
 (x-1,d),&p^2.
 \end{cases}
 \label{half:two-hole-bulk}
\end{equation}
The corresponding total rightward particle displacements are $0,1,1,2$. At contact the transitions are instead
\begin{align}
 (x,0)&\longrightarrow
 \begin{cases}
 (x,0),&a,\\
 (x-1,1),&r,\\
 (x-1,0),&b,
 \end{cases}\notag\\
 (x,\ell-1)&\longrightarrow
 \begin{cases}
 (x,\ell-1),&a,\\
 (x,\ell-2),&r,\\
 (x-1,\ell-1),&b,
 \end{cases}
 \label{half:two-hole-contact}
\end{align}
with displacements $0,1,2$, respectively.

\paragraph{Relative-coordinate spectrum.}
Let $f(x,d)$ be the component of a left eigenmode of $T_{\mathcal R}(\phi)$ at configuration $(x,d)$. Writing these components as a column gives $T_{\mathcal R}(\phi)^T f=\lambda f$, where $\lambda$ is the eigenvalue. In this form the equation sums over the outgoing transitions in Eqs.~\eqref{half:two-hole-bulk} and \eqref{half:two-hole-contact}. The holes occupy cells $x$ and $x+d$. Translation by two sites advances their midpoint $x+d/2$ by one cell and preserves $d$, so a mode of momentum $k_n$ can be written as
\begin{equation*}
 f(x,d)=e^{-ik_n(x+d/2)}g_d,\qquad k_n=\frac{2\pi n}{\ell},
\end{equation*}
where $n=0,\ldots,\ell-1$ and $g_d$ is the amplitude of this mode at relative coordinate $d$. When a single hole moves one cell to the left, the midpoint shifts by $-1/2$ and one particle moves one site to the right. The Fourier and flux phases for this move combine to give $\zeta=e^{ik_n/2+i\phi/L}$. Grouping transitions by their final relative coordinate gives the coefficients
\begin{align}
 A&=a+b\zeta^2,\qquad D=q^2+p^2\zeta^2,\notag\\
 B&=pq\zeta,\qquad C=r\zeta.
 \label{half:two-hole-coefficients}
\end{align}
The interior configurations ($1\leq d\leq\ell-2$) and the two contacts obey
\begin{align}
 \lambda g_d&=Dg_d+B(g_{d-1}+g_{d+1}),\notag\\
 (\lambda-A)g_0&=Cg_1,\notag\\
 (\lambda-A)g_{\ell-1}&=Cg_{\ell-2}.
 \label{half:two-hole-recurrence}
\end{align}
For a trial eigenvalue $\lambda$, set $\Delta=\lambda-A$ and $t=\lambda-D$. When $BC\ne0$, the first contact condition fixes $g_1=\Delta/C$ after normalization to $g_0=1$. The interior recurrence $Bg_{d+1}=t g_d-Bg_{d-1}$ then determines every $g_d$.
Substituting $g_d=z^d$ gives the quadratic $Bz^2-tz+B=0$. For distinct roots $z_+,z_-$ the solution is
\begin{equation}
 g_d=c\,z_+^d+(1-c)z_-^d,\qquad
 c=\frac{g_1-z_-}{z_+-z_-}.
 \label{half:two-hole-mode}
\end{equation}
For a repeated root $z$, the limit is $g_d=[1+d(g_1/z-1)]z^d$. Writing $t/B=2\chi$ gives the recurrence for the Chebyshev polynomials $U_j$ of the second kind. In that notation $g_d=g_1 U_{d-1}(\chi)-U_{d-2}(\chi)$ for $d\geq1$, with $U_{-1}=0$ and $U_0=1$.

The second contact condition selects the eigenvalues. To impose it, let $P_j(\lambda;u)$ be the monic characteristic polynomial for $j$ relative-coordinate sites with a contact at each end. Here $u=\zeta^2$ is held fixed as $j$ varies. For $BC\ne0$, expansion of the tridiagonal determinant along its last row gives $P_j=CB^{j-2}(\Delta g_{j-1}-C g_{j-2})$. Since both amplitudes obey the same interior recurrence, the polynomials satisfy
\begin{equation}
 P_{j+2}=tP_{j+1}-B^2P_j,\qquad j\geq2.
 \label{half:two-hole-polynomial}
\end{equation}
The two-site block has only contact rows. Inserting one interior row gives the three-site block. Their determinants supply the initial values
\begin{equation}
 P_2=\Delta^2-C^2,\qquad P_3=\Delta(t\Delta-2BC).
 \label{half:two-hole-small-ring}
\end{equation}
This polynomial recurrence also applies when $B$ or $C$ vanishes. It involves $\zeta$ only through $u$, since $A,D,B^2,BC$ and $C^2$ are polynomials in $u$. At flux $\phi$ and momentum $k_n$, take $u=u_n(\phi)=e^{i(2\pi n+\phi)/\ell}$ and iterate to $j=\ell$. The $\ell$ roots in $\lambda$ of $P_\ell(\lambda;u_n(\phi))=0$ give the eigenvalues in this block. All $\ell$ momenta together give the full spectrum with multiplicity.

\paragraph{Flux winding.}
To find the winding about $\xi$ in an open point gap, evaluate Eq.~\eqref{half:two-hole-polynomial} at $\lambda=\xi$. Let $\rho_1,\ldots,\rho_m$ be the roots of $P_\ell(\xi;u)$ in $u$, counted with multiplicity ($m=\ell$ at generic times). These roots are fixed as the flux changes. The allowed phases $u_n(\phi)$ are the $\ell$ roots of $u^\ell=e^{i\phi}$, so $\prod_n(\rho_j-u_n(\phi))=\rho_j^\ell-e^{i\phi}$. Multiplying the block determinants over all momenta gives
\begin{equation}
 \det[T_{\mathcal R}(\phi)-\xi I]
 \propto\prod_{j=1}^{m}(\rho_j^{\ell}-e^{i\phi}),
 \label{half:two-hole-determinant}
\end{equation}
up to a flux-independent factor. Each term $\rho_j^\ell-e^{i\phi}$ traces a counterclockwise unit circle centered at $\rho_j^\ell$ as $\phi$ goes from $0$ to $2\pi$. It encloses the origin if $|\rho_j|<1$, so
\begin{equation}
 W_{\mathcal R}(\xi)=\#\{j:|\rho_j|<1\}.
 \label{half:two-hole-winding}
\end{equation}
The point gap at $\xi=0$ therefore closes at some flux precisely when
\begin{equation}
 P_\ell(0;u)=0,\qquad |u|=1,
 \quad \ell=L/2.
 \label{half:two-hole-phase-boundary}
\end{equation}
As $J\tau$ varies, each inward crossing increases the winding by one and each outward crossing decreases it by one, counting multiplicity. The dimer and trimer probabilities involve the incommensurate frequencies $J$ and $\sqrt{2}J$, so the two-hole winding loses the $\pi$ periodicity in $J\tau$ of the single-defect sector.

\paragraph{Winding at $J\tau=1$.}
At $\lambda=0$, put $S_j=(-1)^j P_j(0;u)$. The same recurrence now reads $S_{j+2}=D S_{j+1}-B^2 S_j$. Its characteristic roots are $q^2$ and $p^2u$, since their sum is $D$ and their product is $B^2$. For distinct roots the solution is
\begin{equation}
 S_j=c_1(q^2)^{j-2}+c_2(p^2u)^{j-2},\qquad j\geq2.
 \label{half:two-hole-origin-continuant}
\end{equation}
The initial values in Eq.~\eqref{half:two-hole-small-ring} fix the coefficients through $c_1+c_2=S_2$ and $q^2c_1+p^2u c_2=S_3$. Substitution at $j=\ell$ gives, for $pq>0$,
\begin{equation*}
 \alpha=a-\frac{qr}{p},\qquad
 \beta=b-\frac{pr}{q},\notag
\end{equation*}
\begin{align}
    (-1)^\ell(q^2-p^2u)P_\ell(0;u) = & q^{2\ell-2}(a+\beta u)^2\notag\\
    & \quad -p^{2\ell-2}u^{\ell-1}(\alpha+bu)^2.
 \label{half:two-hole-origin-polynomial}
\end{align}
This polynomial identity also holds at $q^2=p^2u$ by continuity. On the unit circle the second term on the right dominates the first if
\begin{gather}
 p>q>0,\qquad b>|\alpha|,\notag\\
 \left(\frac qp\right)^{\ell-1}(a+|\beta|)<b-|\alpha|.
 \label{half:two-hole-origin-bound}
\end{gather}
Scaling the smaller term to zero preserves the number of zeros inside the circle. The dominant term has $\ell-1$ zeros at the origin and two at $-\alpha/b$, all inside. The prefactor $q^2-p^2u$ on the left accounts for one interior zero, leaving $\ell$ for $P_\ell(0;u)$. Hence $W_{\mathcal R}(0)=\ell$.
At $J\tau=1$, the probabilities in Eq.~\eqref{half:local-probabilities} give $p>q>0$ and
\begin{equation}
 \left(\frac qp\right)^4(a+|\beta|)
 <0.039<0.045<b-|\alpha|.
 \label{half:two-hole-origin-bound-at-one}
\end{equation}
The bound tightens as $\ell$ increases because $q/p<1$. Hence $W_{\mathcal R}(0)=L/2$ for every even $L\geq10$, as stated in Eq.~\eqref{half:two-hole-origin-size-law}.
For $L=4,6,8$, counting the roots directly gives windings $0,2,2$, respectively. The restriction to $\mathcal R$ excludes the permanent zero modes of the full Liouville matrix.

\paragraph{Stationary distribution and localized mode.}
At zero flux, let $\pi(x,d)$ be the stationary probability of configuration $(x,d)$. For $pqr>0$ it is independent of $x$.
The relative coordinate has reflecting endpoints, so the stationary current across each link is zero. For $\ell\geq3$ the interior link probabilities are $pq$ in both directions, giving equal interior weights. The step out of contact has probability $r$ and its reverse has probability $pq$, so each contact carries $\gamma=pq/r$ times the interior weight. Normalization gives
\begin{equation}
 \pi(x,d)=\frac{1}{\ell(\ell-2+2\gamma)}
 \begin{cases}
 \gamma,&d=0,\ell-1,\\
 1,&1\leq d\leq\ell-2.
 \end{cases}
 \label{half:two-hole-stationary}
\end{equation}
For $\ell=2$ both separations are contacts and the same formula assigns probability $1/4$ to each configuration.

For a relaxation mode localized near $d=0$, keep the decaying solution $g_d=z^d$, $|z|<1$, of the interior recurrence on $d\geq0$. Its eigenvalue is $\lambda=D+B(z+z^{-1})=(q+p\zeta z)(q+p\zeta z^{-1})$. Matching it to the contact equation $\lambda=A+Cz$ gives
\begin{equation}
 (C-B)z^2+(A-D)z-B=0.
 \label{half:two-hole-bound-condition}
\end{equation}
At $\phi=k_n=0$, this equation factors as $(z-1)[(r-pq)z+pq]=0$. The root $z=1$ gives the constant mode. The second root decays for $r>2pq$, giving
\begin{equation}
 z_{\rm b}=-\frac{pq}{r-pq},\qquad
 \lambda_{\rm b}=1-\frac{r^2}{r-pq},\qquad r>2pq.
 \label{half:two-hole-bound-mode}
\end{equation}
For $pq=0<r$ the recurrence gives a mode supported entirely at contact, corresponding to $z_{\rm b}=0$. The extended modes at this momentum and flux have $|z|=1$ and fill the band $(p-q)^2\leq\lambda\leq1$. The localized eigenvalue lies below its lower edge since $\lambda_{\rm b}-(p-q)^2=-(r-2pq)^2/(r-pq)$. By Eq.~\eqref{half:local-probabilities}, the threshold $r=2pq$ satisfies $\sin^2(\sqrt{2}J\tau)=\sin^2(2J\tau)$. Its first positive solution $\tau_{\mathrm b}$ and the inverse localization length for $r>2pq$ are
\begin{equation}
 J\tau_{\mathrm b}=\frac{\pi}{2+\sqrt2}\simeq0.920151,
 \quad \kappa_{\mathrm b}=-\log|z_{\rm b}|.
 \label{half:binding-threshold}
\end{equation}
At the threshold $z_{\rm b}=-1$ and the mode joins the lower band edge. At $J\tau=1$, $r>2pq$ and $g_d=z_{\rm b}^d$ alternates in sign as it decays away from contact. On a finite ring the two contact modes hybridize, with exponentially small splitting at large $\ell$ and a smooth crossover at the threshold. Their exact eigenvalues follow from Eq.~\eqref{half:two-hole-polynomial}. Accumulation at a physical boundary is discussed in Sec.~\ref{half:nhse}.

\begin{figure*}[tbp]
 \centering
 \includegraphics[width=\textwidth]{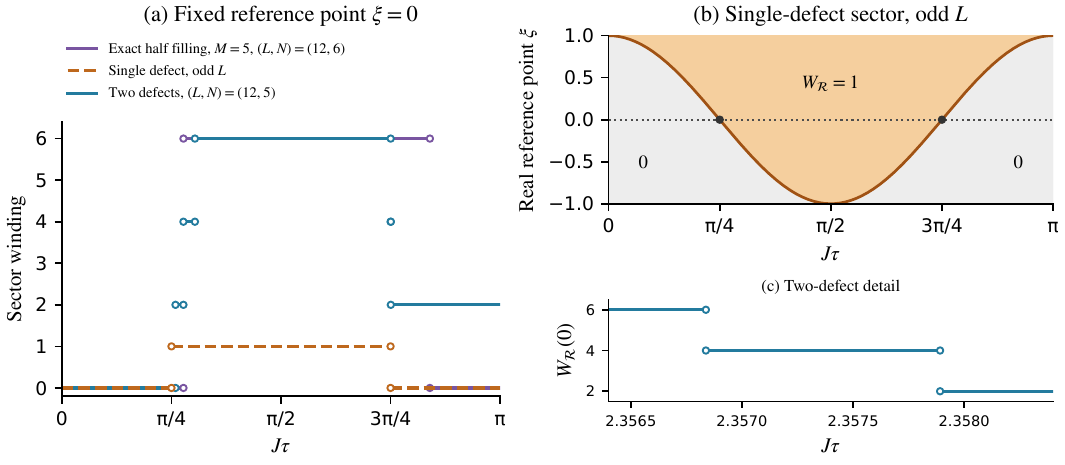}
 \caption{Feedback-time-driven sector topology in the hard-wall limit.
 (a) Reduced configuration-block windings at $\xi=0$ for the transient $M=5$ block at $(L,N)=(12,6)$, the single-defect sector on odd rings, and the two-defect invariant sector at $(L,N)=(12,5)$. The first two curves follow the exact inequalities in the text. The two-defect curve uses the polynomial root count. Over $0\leq J\tau\leq\pi$, the transient block has winding six between the numerically determined critical times $J\tau\simeq0.871290,2.638090$, and zero outside. At a phase boundary the corresponding winding is undefined, as indicated by open markers.
 (b) Exact single-defect phase diagram for any odd $L=2N+1$ and real $-1<\xi<1$. The boundary $\xi=\cos(2J\tau)$ closes the point gap. The dotted line marks $\xi=0$.
 (c) Enlargement of the narrow two-defect interval with winding four in (a).
 Over the full scan, the two-defect windings are successively $0,2,4,6,4,2$, with critical times $J\tau\simeq0.814267,0.871059,0.953473,2.356838,2.357892$. Each crossing involves a conjugate pair of polynomial roots. Independent configuration-matrix determinants verify the windings on refined flux meshes, including this narrow interval. The full Liouville matrix has measurement-induced zero eigenvalues, so its winding at the origin is undefined.}
 \label{fig:half-phase-transitions}
\end{figure*}

\subsection{Comparison at fixed defect number}
\label{app:fixed-defect-comparison}
Let $T_M(\phi)$ denote the diagonal block at fixed cluster number $M$. There are $h = L - N - M$ defects in this sector, and at most $N-M$ clusters contain more than one particle. For one hole defect at exact half filling, Eq.~\eqref{half:transient-determinant} gives
\begin{equation}
 \left(\frac{\lambda-q}{p}\right)^{M-1}(\lambda-a)
 = b\,e^{i(2\pi j+N\phi)/L}
 \label{half:one-hole-transient-roots}
\end{equation}
for $j=0,\ldots,L-1$. At $J\tau=1$, $|a-q|<p$ and $b>0$. 
For $M\gg1$, it follows that $|\lambda-q|=p+O(M^{-1})$, and the allowed phases sample this circle densely. For one hole defect on an odd ring, Eq.~\eqref{half:single-defect-spectrum} samples the circle $|\lambda-q|=p$. The two blocks thus have the same circle at $L\to\infty$, although their windings around the origin are $N$ and $1$, respectively.

For two defects ($h=2$), $L=2N$, $2N+1$, and $2N+2$ correspond to $N-M=2,1,0$, respectively.
In each block, only an $\mathcal{O}(M^{-1})$ fraction of the configurations allow the two defects to come into contact or a defect to encounter a cluster containing more than one particle.
In the remaining configurations, each hole defect independently stays in place or advances with probabilities $q$ and $p$, respectively, giving the bulk dispersion
\begin{equation}
 F_2(k_1,k_2)=(q+p e^{ik_1})(q+p e^{ik_2}).
 \label{half:two-hole-bulk-dispersion}
\end{equation}
Thus normalized traces of fixed products of $T_M(\phi)$ and its adjoint converge to those of the two independent walks. In particular, for any fixed $\xi$, the singular values of $T_M(\phi)-\xi I$, counted with equal weight, have the limiting distribution of $|F_2(k_1,k_2)-\xi|$ for independent uniform momenta. Two holes in the same gap beside a single particle instead follow the trimer probabilities $(a,r,b)$ in Eq.~\eqref{half:local-probabilities}. Modes localized at such contacts can contribute additional spectral branches even as their relative weight vanishes [Eq.~\eqref{half:two-hole-bound-mode}].

To count the winding about the origin, multiply each transition weight by $t^s$, where $s$ is the number of holes that stay in their gap, and decrease $t$ from one to zero. At $t=0$ every hole advances one gap, permuting the configurations. A cluster of $n$ particles followed by $e$ excess holes then contributes $ne$ to the total rightward particle displacement. At fixed cluster lengths, the mean number of excess holes per gap is $h/M$. Summing the resulting flux phases over the $D_M$ configurations of the block gives the winding $D_MhN/(LM)$ at $t=0$. It coincides with the winding $W_M(0)$ of the physical block at $t=1$ if the point gap at the origin remains open for every flux along the deformation. At $J\tau=1$, this is the case for $h=1$ with $N\geq3$, where the deformation only reduces the stay terms in Eqs.~\eqref{half:transient-determinant} and \eqref{half:single-defect-determinant}, and for the invariant sector with $h=2$ and $L\geq10$, where eliminating the separated two-hole walks gives a contact recurrence whose ratio of stay to forward weights approaches $t^2|a-rq/p|/b<1$ uniformly in $t$ and $\phi$. The count then reproduces the exact windings $N$, $1$, and $L/2$ in Eqs.~\eqref{half:transient-phase-diagram}, \eqref{half:single-phase-diagram}, and \eqref{half:two-hole-origin-size-law}, respectively. In the other blocks, the gap can close along the deformation, and $W_M(0)$ on a finite ring generally deviates from this count. Nevertheless, all but an $\mathcal{O}(M^{-1})$ fraction of the configurations obey the independent-defect dynamics with the bulk eigenvalues $\prod_{i=1}^{h}(q+pe^{ik_i})$. One flux cycle shifts every defect momentum $k_i$ by $2\pi/L$, and each factor $q+pe^{ik_i}$ winds once around the origin over the Brillouin zone for $p>q$. Each configuration therefore contributes $h/L$ to the winding in the bulk, which gives, at fixed $h$ and $N-M$,
\begin{equation}
 \lim_{L\to\infty}\frac{L W_M(0)}{D_M}=h.
 \label{half:fixed-defect-winding}
\end{equation}

\subsection{Feedback-time-dependent phase diagrams}
\label{app:half-phase-transitions}

Figure~\ref{fig:half-phase-transitions} illustrates the transitions discussed in Sec.~\ref{half:phase-transitions}.
Panel (a) compares the three reduced configuration blocks at $\xi=0$. For the transient block at $L=12$, $N=6$, the numerical critical times are obtained from the equality in Eq.~\eqref{half:transient-phase-diagram}. For the single defect, Eq.~\eqref{half:single-phase-diagram} gives the boundaries $J\tau=\pi/4$ and $3\pi/4$ at $\xi=0$. Panel (b) gives the exact single-defect phase diagram for real $-1<\xi<1$. For the two-defect sector at $L=12$, $N=5$, the critical times follow from the unit-circle root crossings in Eq.~\eqref{half:two-hole-phase-boundary}. Panel (c) resolves a narrow intermediate phase.

\end{document}